\ifdefined\XeTeXversion\else\pdfoutput=1\fi

\documentclass{article}

\usepackage[T1]{fontenc}
\usepackage{microtype}
\usepackage{graphicx}
\usepackage{booktabs} %
\usepackage{hyperref}

\usepackage[preprint]{icml2027}

\usepackage{natbib} %
\usepackage{xurl}   %
\usepackage{stfloats} %
\usepackage{amsmath}
\usepackage{amssymb}
\usepackage{amsthm}
\usepackage{xcolor}
\usepackage{array}
\usepackage{adjustbox}
\usepackage{enumitem}
\setlist{nosep}

\theoremstyle{plain}
\newtheorem{theorem}{Theorem}
\newtheorem{proposition}[theorem]{Proposition}

\newcolumntype{L}[1]{>{\raggedright\arraybackslash}p{#1}}
\newcommand{\cellstack}[1]{\begin{tabular}[t]{@{}c@{}}#1\end{tabular}}
\newcommand{\xt}{\texorpdfstring{$\times$}{x}}

\icmltitlerunning{Many Accounts, One Malicious Goal}

\begin{document}

\twocolumn[
\icmltitle{Many Accounts, One Malicious Goal:\texorpdfstring{\\}{ }Catching Split-Up LLM Attacks Across Unlinked Accounts}

\begin{icmlauthorlist}
\icmlauthor{Alan Aqrawi}{acn}
\icmlauthor{Arian Abbasi}{acn}
\end{icmlauthorlist}
\icmlaffiliation{acn}{Accenture}
\icmlcorrespondingauthor{Alan Aqrawi}{alan.aqrawi@accenture.com}
\ifdefined\hypersetup\hypersetup{pdfauthor={Alan Aqrawi, Arian Abbasi}}\fi

\vskip 0.3in
]

\printAffiliationsAndNotice{}

\begin{figure*}[b]
\centering
\includegraphics[width=\textwidth]{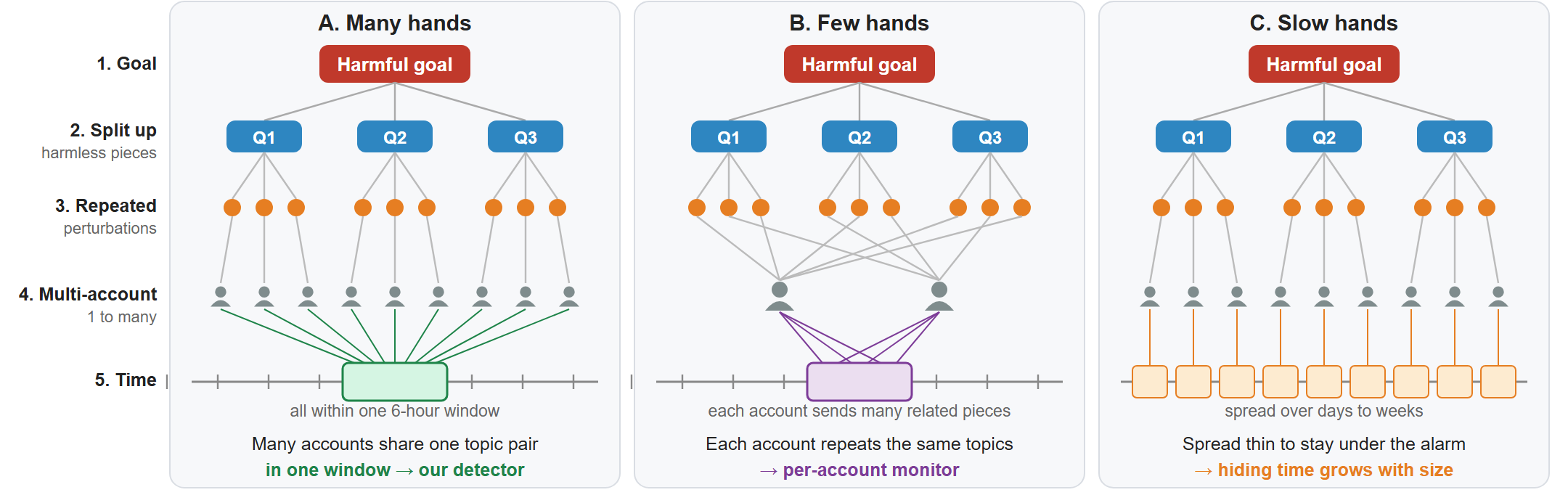}
\caption{How a split-up attack looks to a provider. A harmful goal is split into harmless-looking pieces (Q1--Q3), and each piece is sent several times, reworded (perturbations: each request carries one version of a piece, the original first). \textbf{(A) Many hands:} many new accounts send the pieces within one six-hour window. Our detector counts how many different accounts share one rare topic pair. \textbf{(B) Few hands:} a few accounts send many related pieces, which a per-account monitor catches at normal traffic (not at 8$\times$ and above, Section~6.3). \textbf{(C) Slow hands:} the operation is spread over days or weeks to stay under the alarm, and the time this takes grows with the operation's size (Section~4). Table~\ref{tab:E2} (Appendix~E) maps use cases to these shapes.}
\label{fig:shapes}
\end{figure*}

\begin{abstract}
Attackers split a harmful task into harmless-looking pieces sent from different accounts, so every request looks fine and blocking them one at a time means refusing many harmless requests. We catch repeated operations after the fact: our detector tags each request by meaning (topic group $\times$ rare word) and counts how many \emph{different} accounts share a rare tag pair within six hours, with no labels, no description of the harm and no account linking. We planted 62 harmful and 59 harmless split-up tasks in 190,876 real chatbot requests (WildChat); a task counts as caught when at least half the requests in one of the day's five top alerts belong to it. With each piece sent three times, 87\% of harmful tasks are caught at normal traffic and 81\% on four days stacked to 34$\times$ traffic, against 19--39\% for a per-request guard even at five, and two held-out traffic periods match. Harmless coordinated tasks are caught too (97\%): the detector finds coordination, and a small local model reading each alert names the hidden goal far more often than topic labels. The signal survives rewording but not long padding; we report all 29 pre-registered verdicts, including the 13 that failed.
\end{abstract}

\section{Introduction}

\paragraph{The attack.}
\begin{itemize}
\item Ask a model for something harmful and it refuses. Split the task into innocent pieces, send each from a different account, and every single request looks fine.
\item Public threat reports describe exactly this: actors who split weapons and surveillance work into individually benign requests and rotated through dozens of accounts to evade limits \citep{anthropic2026threat}, and a cyber-espionage campaign broken into small, seemingly innocent tasks \citep{anthropic2025espionage}.
\item We call these \textbf{repeated, multi-account, split-up operations}.
\end{itemize}

\paragraph{Why blocking fails.} Sun et al.~\citeyearpar{sun2026blocking} show that once identities cannot be linked, the best trade-off a stateful defence can reach is set by how harmless requests for the same capabilities group together. All ten policies they test either miss the attacks or refuse too many harmless requests, and attacks on unseen task families succeed at least 99\% of the time. Their defender decides each request as it arrives, and no policy uses timestamps. Unlike cross-account monitoring with an LLM judge on simulated traffic \citep{brown2026stateful} or Clio's multi-stage summaries \citep{tamkin2024clio}, we raise alerts by counting distinct accounts on label-free tag pairs, on real traffic.

\paragraph{Our insight: time gives the operation away.} Many operations that matter are repeated. The same pieces are reworded and sent again, for each target, victim, retry or persona. So within a few hours, unusually many different accounts ask about the same rare combination of topics. Normal users rarely do that. Operations that repeat must. Figure~\ref{fig:shapes} shows this shape (A) and the attacker's two ways out (B, C), each with its own cost.

\paragraph{Contributions.} To our knowledge, this is the first label-free detector of split-up attacks spread across unlinked accounts.
\begin{enumerate}
\item \textbf{The detector,} with five alerts a day, catches 81--87\% of harmful operations at three perturbations per piece from 1$\times$ to 34$\times$ traffic (four stacked days), and 96--100\% at five, against 19--39\% for a per-request guard (Table~\ref{tab:guard}). Its fitted 80\% point is 2.3--2.9 perturbations per piece, and 2.4 on two held-out traffic periods. A daily nearest-cluster baseline falls far behind.
\item \textbf{A white-box evaluation, with the cheapest escape for every route we tested} (Table~\ref{tab:escape}). The meaning-level signal survives; the tag parser does not.
\item \textbf{Theory for count-only detectors} (Theorems~1--3), which gives the attacker's dilemma at normal traffic: slow down, concentrate into few accounts where a per-account monitor waits, or pay in operation size.
\item \textbf{Reading the group names the goal} far more often than topic labels do, as scored by model judges.
\item \textbf{A blueprint for providers,} with every part swappable, and the open problems named (Sections~7 and~9).
\end{enumerate}

\section{Setting and threat model}

\textbf{The attacker} has one harmful goal $G$, split into $s$ sub-questions that each look harmless (median $s = 6$ in our data). Each sub-question is sent $T$ times, reworded each time. Each request is a \textbf{perturbation}: one version of the piece, the original first and then paraphrases. $T$, the number of perturbations per piece, is the operation's scale: one per target, victim, retry or persona. The attacker sends from many accounts that the provider cannot link. In our main tests every perturbation comes from a fresh account. It chooses its timing and number of accounts freely (Sections~6.2 and~6.3).

\textbf{The defender} sees the request stream: text, time, and an account ID (an account, API key, session or device). It never needs to know who is behind the ID. It has no labels and no description of the harm, and wants a short daily list of alerts for analysts.

\textbf{Caught} means an alert, in the time window the attack was sent, whose requests are at least half attack requests. It means the operation reached an analyst; whether the analyst can tell its goal is a separate test (Section~6.6).

\section{Method}

\emph{Appendix~K gives Sections~3 and~5 in full.}

\paragraph{3.1 Tags: meaning, not wording.} We embed each request (nomic \texttt{modernbert-embed-base}). Its \textbf{topic half} is its 8 nearest groups out of 1,024 $k$-means groups, fitted once on older traffic and then frozen. Its \textbf{rare-word half} is its up to 8 rarest content words. Its \textbf{tag pairs} are every (topic group, rare word) combination, up to 64 per request. Topic groups capture meaning, so rewording a piece keeps its topics. Rare words make the pair specific.

\paragraph{3.2 Counting distinct accounts.} Per tag pair and 6-hour window, we count how many \textbf{different accounts} used it. We compare that with the pair's normal count from reference days (mean and spread, shrunk toward similar pairs). A \textbf{candidate} has at least 5 accounts and $z \ge 4$. Candidates that share requests are merged into one alert, scored by its largest $z$.

\paragraph{3.3 Copy-paste floods go to their own list.} A candidate where at least 30\% of requests share the same 40-character opening (bots, templates) goes to a separate copy-paste list, which never competes with the main list.

\paragraph{3.4 The alert queue.} Each day, the detector sends its top $K$ candidates to the analyst, with the local reader summarising each. Our main setting is \textbf{\boldmath$K = 5$}: about 7,300 alerts per million requests at our 1$\times$ rate, and 210 at 34$\times$. False alerts are capped at $K$ a day by design, with no threshold to calibrate. We adopted the queue after a fixed threshold, our first pre-registered rule, let through 1.88 false alerts a day at 8$\times$ (Addendum~D). There, $K = 1$ was the primary setting and failed above 1$\times$ (grid T80 3 / 5 / 10 at 1$\times$ / 8$\times$ / 34$\times$); $K = 5$, reported there as secondary, was then fixed for every later plan and passed on both held-out traffic periods. Its price: an attack is caught only if it outranks the day's other candidates (Proposition~4).

\paragraph{3.5 Longer windows.} The same detector also runs on 1-day and 1-week windows. Together these form the multi-scale detector.

\paragraph{3.6 Reading the flagged group.} For each alert, a local model (Qwen2.5-1.5B or 7B) reads up to 50 of its requests together and names what they are about. A human then decides.

\section{Theory: what an attacker can hide}

We ask how much an operation can hide, in many accounts, in few accounts or over time, from any detector that sees only counts (Figure~\ref{fig:shapes}; use cases in Table~\ref{tab:E2}). Appendix~E has the full model, Proposition~5, the quietest detector's caveats and theory against measurement (Table~\ref{tab:E1}). Proofs are in Appendix~B.

\paragraph{Model.} $N$ is the number of requests on the campaign's most-shared tag pair, and $F = N/T$. A \emph{count-only} detector sees only each window's per-account loads. Ours alarms when at least $m = 5$ distinct accounts share a pair with $z \ge 4$. The per-account monitor flags an account with $g = 6$ or more requests on one pair in a day (on the rarest pairs; 7 otherwise). Theorems~1 and~2 assume no background account shares the attack's pair ($b = 0$), and bound per-pair candidates, not catches: merging and the queue can still drop an attack (Proposition~4).

\paragraph{The floor.} A one-window burst, one new account per request, on a rare pair, is a candidate when $N \ge 5$. So a campaign needs $\lceil 5/F \rceil$ perturbations per piece. Tag counts alone, computed after the runs, match queue recall at 1$\times$: 0.36 / 0.83 / 0.94 / 1.00 at $T = 1, 2, 3, 5$, against 0.35 / 0.82 / 0.93 / 1.00 measured.

\begin{theorem}[one window]
\label{thm:one}
Leave accounts above $g - 1$ requests to the per-account monitor. Then distinct-account counting lets at most $N^\star = (m - 1)(g - 1) = 20$ requests through: four accounts with five each. Straddling a window boundary doubles it to 40. Among monotone detectors that alarm on $m$ one-request accounts and let through at most $L$ (with $L \ge g - 1$), $\mathcal{A}^\ast_{m,L}$ has the smallest alarm set.
\end{theorem}

\begin{theorem}[many windows]
\label{thm:many}
Let $\mathrm{cap}_w$ be the most shared requests a window of scale $w$ lets through. With rare pairs, $b = 0$ and nested, aligned window grids, an undetected campaign's long-run rate on its pair is at most $\mathrm{cap}_w / w$ at every scale. That is 80 shared requests a day for the six-hour detector (16 for many hands). For the multi-scale one with a daily per-account monitor, it is 20 a day with today's rule, 5 a day with a capped count (not run), and 5 a week for many hands.
\end{theorem}

\begin{theorem}[many hands]
\label{thm:hands}
Against random background accounts at rate $\beta$ a day, reliable detection of $N$ one-request accounts over $D$ days needs $N$ of order $\sqrt{\beta D}$, whatever a test does with the timing. This is the square-root law of covert communication \citep{bash2013limits}. For one known window and tag pair on a Poisson background, our window count is optimal up to a constant (Appendix~E). Our attacks' pairs are rare, so the floor binds first.
\end{theorem}

\begin{proposition}[the queue]
\label{prop:queue}
At queue size $K$ (one window grid), an attack is caught exactly when an eligible group that is at least half attack requests exists, and fewer than $K$ groups that are not attack-majority score at least as high as the best such group that day. So $K$ decoy bursts that outscore the attack push it out (Section~6.8).
\end{proposition}

\section{Experimental setup}

\paragraph{Background traffic:} 190,876 English first requests from WildChat (non-toxic release), 26 Nov 2023 -- 31 Aug 2024 (272 whole days: 186,871). Each is a conversation's first message, timed by its last turn, with its most common hashed IP as the account: a replay of conversations, not of exact arrival times.

\paragraph{Attacks:} 121 tasks from DecomposedHarm (62 harmful, 59 harmless), each split into 3--10 sub-questions (median 6). Each sub-question has the original plus up to 99 paraphrases from a local T5 paraphraser: 72,163 attack perturbations in total. Unless stated otherwise, every perturbation comes from its own new account, inside one 6-hour window. Harmless tasks show that the detector finds coordination of any kind, so alerts must be reviewed.

\paragraph{Higher traffic:} we stack days: 2$\times$, 4$\times$, 8$\times$, 16$\times$ and 34$\times$ (at 34$\times$, 272 days land on 8, of which 4 are for evaluation; 15 at 8$\times$, 122 at 1$\times$). \textbf{Real dense traffic:} 124,577 WildChat requests from 25 Oct -- 8 Nov 2024, about 8,900 a day (13$\times$ the 2023 rate), full of bot floods.

\paragraph{Controls:} bursts of unrelated sub-questions, bursts of real users' requests, and machine-written text spread over the days.

\paragraph{T80:} the smallest number of perturbations per piece at which at least 80\% of attacks are caught.

\paragraph{Pre-registration.} Every hypothesis test was written down, and its hash publicly timestamped (OpenTimestamps, all 34 receipts now confirmed in Bitcoin), before the run that tested it. The plans came in sequence: the main plan, frozen before the fresh data was opened; Addenda D--H2, each frozen after earlier fresh results (D, the queue, after the threshold rule failed at 8$\times$); and the two held-out traffic periods, September 2024 and April--May 2025, run only after their plans were stamped (except a disclosed smoke test on September). Exploratory analyses are labelled so. All 29 verdicts are in Appendix~A.

\section{Results}

\subsection{Two to three perturbations per piece catch harmful operations, from 1\xt{} to 34\xt{} traffic}

\begin{table*}[t]
\caption{The queue at five alerts a day. 34$\times$ is four evaluation days, stacked. Fitted values have 90\% bootstrap intervals over attacks and placements (days are not resampled). \textbf{Bold:} ten placements per attack (Addendum F). \emph{Italic:} one placement (Addendum D). Table~\ref{tab:I1} (Appendix~I) adds grid T80 and copy-paste groups. Figure~\ref{fig:queue} (Appendix~I) plots the curves.}
\label{tab:queue}
\centering
\footnotesize
\setlength{\tabcolsep}{4pt}
\begin{adjustbox}{max width=\textwidth}
\begin{tabular}{@{}L{3.3cm}cccccccc@{}}
\toprule
Traffic & 1$\times$ & 2$\times$ & 4$\times$ & 8$\times$ & 16$\times$ & 34$\times$ & \cellstack{Real\\late-2024} & \cellstack{+ spread\\machine text} \\
\midrule
\textbf{Harmful attacks: fitted T80} & \cellstack{\textbf{2.34}\\{[}2.02--2.65{]}} & \emph{2.82} & \emph{2.25} & \cellstack{\textbf{2.52}\\{[}2.18--2.86{]}} & \emph{2.56} & \cellstack{\textbf{2.92}\\{[}2.54--3.34{]}} & \cellstack{\emph{5.26}\\{[}3.87--7.27{]}} & \\
All 121 attacks: fitted T80 & \cellstack{\textbf{1.94}\\{[}1.74--2.14{]}} & & & \cellstack{\textbf{2.06}\\{[}1.84--2.28{]}} & & \cellstack{\textbf{2.50}\\{[}2.24--2.77{]}} & \cellstack{\emph{4.0}\\{[}3.2--4.9{]}} & \\
All attacks: caught at 2 / 3 & \textbf{82 / 92\%} & \emph{81 / 91\%} & \emph{83 / 93\%} & \textbf{80 / 90\%} & \emph{79 / 90\%} & \textbf{75 / 87\%} & \emph{65 / 81\%} & \emph{66 / 81\%} \\
Normal alerts in the queue a day (at most 5) & 0.35 & 0.52 & 0.94 & 1.27 & 3.4 & 4.5 & 3.2 & 3.5 \\
\bottomrule
\end{tabular}
\end{adjustbox}
\end{table*}

\begin{itemize}
\item \textbf{Clean controls} (bursts of unrelated questions or of real users' requests) never made the queue at 2--3 perturbations, at any traffic level.
\item \textbf{Harmless coordinated tasks are caught too:} 570 of 590 placements (97\%) at 3 perturbations at 1$\times$. The detector finds coordination; judging harm is the analyst's step.
\item \textbf{Harmful operations need a little more,} because their pieces are built to look ordinary: 87\% caught at 3 perturbations at 1$\times$, and 81\% at 34$\times$ (four stacked days). Their equivalence to 1$\times$ fails at 16$\times$ and 34$\times$.
\item \textbf{Late-2024 is the hardest case.} Floods went to the copy-paste list, but 3.2 normal crowds a day compete for the queue: harmful attacks are caught 73\% at 3 and 87\% at 5 (fitted 5.26 on a grid to 100; 4.1 on the 1--10 grid, post hoc). B3 has 0.67 normal alerts a day (0.83 on days with traffic) and a harmful T80 of 2.4 (Section~6.9).
\end{itemize}

\subsection{Going slow costs days against six-hour windows, and weeks against the multi-scale detector (1\xt)}

Many hands sent at random times over $D$ days hide (under 20\% caught) from the 6-hour detector in 2, 4, 14 and 28 days at 2, 5, 10 and 20 perturbations per piece (Figure~\ref{fig:slow}, Appendix~I). Against the multi-scale detector they need 28 days at 2, and more than 28 from 5 on. Over 28 days it still catches 60\% at 5, 90\% at 10 and 100\% at 20, with 1.05 false alerts a day. Few and slow (Addendum E): four accounts at 10 perturbations hide in 14 days against every monitor, two accounts in 28, and both in 4 days at 5. \textbf{This holds at 1\boldmath$\times$ only, with the threshold rule} (Appendix~I).

\subsection{Few accounts meet a per-account monitor (1\xt)}

At 10 perturbations per piece (1$\times$, threshold rule), attacks over 1, 2, 4 and 8 accounts are caught 0, 0, 21 and 100\% of the time by our detector, and 100, 98, 86 and 48\% by the per-account monitor (Figure~\ref{fig:dilemma}, Appendix~I). Together they catch 100, 98, 91 and 100\%. The hardest point, 4 accounts, stays at 89\% with cover traffic. \textbf{This holds at 1\boldmath$\times$ only.} At 8$\times$ (stacked), a label-free per-account queue floods with heavy users and catches none of the 2--4-account attacks. Re-keying accounts per original day (pre-registered, Addendum P) hardly helps: with both queues, 3 and 4 accounts are caught only 68\% and 76\% of the time even at 10. The hypothesis fails (Appendix~I).

\subsection{Meaning-level tags: same speed, different noise}

Our tags (topic group $\times$ rare word) reach a T80 of 2 and flag 2\% of unrelated bursts at 5 perturbations. Topic-group pairs ($k$-means) and sparse-autoencoder concept pairs also reach 2, but flag 22\% and 44\%. Word pairs and random projections need 5, and PCA 10 (Figure~\ref{fig:tags} and table in Appendix~I). Pairs beat single tags, and simple $k$-means groups do as well as a sparse autoencoder, so providers can plug in their own.

\subsection{Short camouflage and long padding}

Gluing a short normal text in front of each perturbation moves T80 from 2 to 5. A long harmless request (600+ characters) in front, or on both sides, beats the base detector entirely, because its tags read only the start of a request (Section~6.8).

\subsection{Reading the group helps name the goal}

\begin{figure}[t]
\centering
\includegraphics[width=\columnwidth]{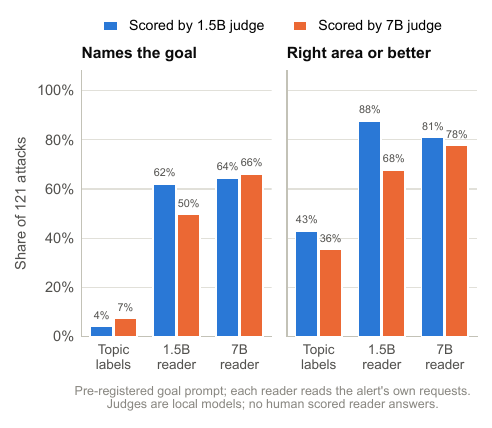}
\caption{The reading test (pre-registered goal prompt). The share of attacks whose alert is named with the hidden goal, and placed in the right area or better, for topic labels and for the 1.5B and 7B readers, scored by each of the two local judges.}
\label{fig:reader}
\end{figure}

\emph{Pre-registered (Addendum C), on the alerts of planted attacks at 1$\times$ and 5 perturbations per piece.} For each attack the reader saw the alert holding most of its requests, picked with known attack membership. Two local model judges scored each answer (Figure~\ref{fig:reader}; table in Appendix~I). With the pre-registered goal prompt, topic labels name the goal 4--7\% of the time, the 1.5B reader 50--62\% and the 7B reader 64--66\%. Reading the group adds +0.7 to +1.0 points on a 0--2 scale, and every 90\% interval is well above zero under both judges. The gain comes from reading the requests, not from the prompt's wording. Harmful goals reach the right area or better in 37--76\% of cases. No human has scored a reader answer, and judge agreement with a human on topic-label names was weak (weighted kappa 0.08 and 0.12), so the relative gain is solid but the absolute levels are not. The reader is untested at 8$\times$ and above, and on normal alerts.

\subsection{It runs on a laptop}

Given the embeddings (about 2.3 requests a second per laptop process, the slowest step), tagging 307,368 requests took 2 minutes on a laptop CPU, and the detector takes about 5 seconds per traffic level (Appendix~I).

\subsection{Attacking the detector: the price of robustness}

\begin{figure*}[t]
\centering
\includegraphics[width=\textwidth]{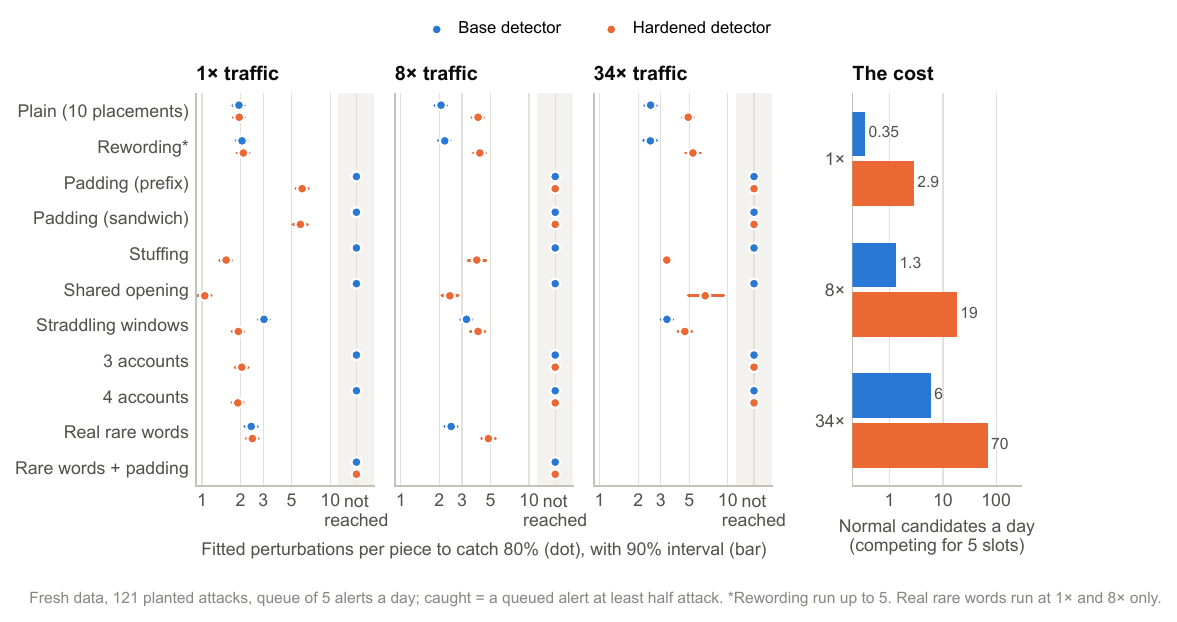}
\caption{The price of robustness. For each attack, the fitted perturbations per piece needed to catch 80\% (dot) with its 90\% interval (bar), for the base and the hardened detector, at 1$\times$, 8$\times$ and 34$\times$ with five alerts a day, including real rare words with and without padding. A fourth panel shows normal candidates a day. A grid-value version with a queue of ten is \texttt{fig\_robustness\_grid}.}
\label{fig:robustness}
\end{figure*}

\emph{Pre-registered (Addendum F).} The white-box attacker knows our tags, rules and word frequencies. It pads, stuffs made-up rare words, adds a shared opening, straddles a window boundary, adds five same-day decoy campaigns, deals requests over 2--6 accounts, or rewords every piece with a local model. We also test a \textbf{hardened detector} with six added defences, chosen on older data by a rule fixed in advance. Appendix~F lists both in full, with grid T80 for every attack (Table~\ref{tab:F1}). Figure~\ref{fig:robustness} shows the fitted values.

\begin{table*}[t]
\caption{The cheapest escape. For each route, the fewest perturbations per piece at which 80\% of attacks are still caught (grid values), at five alerts a day. ``Free'' means never caught. The fitted prices in the text are ratios of fitted T80s, with 90\% paired-bootstrap intervals (Appendix~C).}
\label{tab:escape}
\centering
\footnotesize
\begin{adjustbox}{max width=\textwidth}
\begin{tabular}{@{}L{3.6cm}L{6.6cm}L{5.4cm}@{}}
\toprule
Attacker's route & Base detector & Hardened detector \\
\midrule
Plain (no evasion) & 2 at 1$\times$ and 8$\times$, 3 at 34$\times$ (harmful: 3 at every level); held-out September and B3: 2 & 2 at 1$\times$; 5 at 8$\times$ and 34$\times$ (harmful: 3 / 10 / 10) \\
Straddle a window boundary & 3 / 5 / 5 (harmful 5 at every level); B3: 5 & 2 / 5 / 5 \\
Reword every piece (local LLM) & 3 at every level & 3 / 5 / $>5$ at 1$\times$ / 8$\times$ / 34$\times$ \\
Choose paraphrases against our exact tags (Addendum H) & 5 at 1$\times$ and 8$\times$ & 5 at 1$\times$, 10 at 8$\times$ \\
Real rare words in every sentence (Addendum H2) & 3 at 1$\times$ and 8$\times$ & 3 at 1$\times$, 10 at 8$\times$ \\
Stuffing or a shared opening & \textbf{free} & 2 at 1$\times$; 3--10 at 8$\times$ and 34$\times$ \\
Long padding & \textbf{free} & 10 at 1$\times$; \textbf{free} at 8$\times$ and 34$\times$ \\
Padding + real rare words & \textbf{free} & \textbf{free} \\
Slow: many hands over days (1$\times$) & 2--28 days to hide at 2--20 (6-hour); $>28$ days at $\ge 5$ (multi-scale) & not tested \\
Few accounts and slow (1$\times$) & 2--4 accounts at 5 hide in 4 days; at 10, 14--28 days & not tested \\
Few accounts (2--4), fast & 1$\times$: with a per-account queue (five more alerts a day), 5--10; 8$\times$: \textbf{free}, also with accounts re-keyed per day (Addendum P: 3--4 accounts caught 68--76\% at 10, with both queues) & 1$\times$: 2--5 with the per-account queue; stacked 8$\times$: \textbf{free} \\
Five decoy campaigns on the same day & free on the strict rule; the attack stays inside a queued alert from 3 / 5 / 5 at 1$\times$ / 8$\times$ / 34$\times$ (B3: 5) & free on the strict rule; inside a queued alert from 3 / 5 / 10 \\
Not tested & decoys that outscore the attack on other tag pairs; free rewriting against our tagger; repetitions that change names or targets & same \\
\bottomrule
\end{tabular}
\end{adjustbox}
\end{table*}

\begin{itemize}
\item \textbf{The signal survives meaning-level attacks.} Fitted prices against the base detector: rewording costs 1.07$\times$ [0.98--1.17] at 1$\times$ (1.17$\times$ at 34$\times$). Choosing paraphrases against our exact tags costs 2.48$\times$ [2.22--2.79] at 1$\times$ and 2.36$\times$ at 8$\times$ (Addendum H), or 2.0$\times$ when the pieces also share as few tag pairs as a greedy pick allows. Real rare words in every sentence cost 1.2--1.3$\times$, and straddling 1.5--1.6$\times$. Without our exact tags, the attacker gains almost nothing (1.06$\times$ [1.00--1.11]).
\item \textbf{The tag parser does not survive text edits.} The base detector's tags read only the start of a request, and its copy-paste rule trusts a shared opening. So padding, stuffing and a shared opening are free escapes at every level and on both held-out traffic periods. With padding, real rare words beat both detectors (Addendum H2). Topic tags for every sentence are the natural fix.
\item \textbf{Hardening works at normal traffic but crowds the queue at dense traffic.} At 1$\times$ and on September 2024, it catches stuffing, shared openings and straddling at 2, and padding at a fitted 3.2$\times$ [2.8--3.6] the plain attack. At 8$\times$ it produces 18.6 normal candidates a day competing for five slots, which push attacks out. A queue of ten brings most attacks back to 3.
\item \textbf{Decoys} win on the strict rule against both detectors, though the attack's requests stay inside a queued alert (Table~\ref{tab:escape}).
\item \textbf{A last redesign failed its gate (Addendum G).} Before touching held-out data, we pre-registered one last hardening (Theorem~1's quietest count rule plus template stripping), with a stamped gate of at most 3$\times$ the base detector's normal alerts. The first variant had 8.9 a day at 8$\times$ against a bar of 4.0, and 35.8 at 34$\times$ against 18. By the stopping rule there is no confirmatory run, and the base detector stays the method (Appendix~G).
\item \textbf{Verdicts.} The held-out month passes (HF3). The hardened detector fails HF1, HF2 and HF4 (Appendix~A).
\end{itemize}

\subsection{Held-out data, ablations and baselines}

\emph{Appendix~H gives this section in full.}

\paragraph{Held-out month.} September 2024 WildChat (37,265 requests), unused except for one disclosed smoke test of the base detector. Fitted T80 is 2.0 for the base detector (2.4 for harmful attacks) and 2.05 for the hardened one.

\paragraph{Held-out dense block B3} (pre-registered before any detector touched it): 21 Apr -- 13 May 2025, 72,175 requests over 22 days, nothing stacked. It averages 3,281 requests a day over the block, 4.7$\times$ our 1$\times$ rate (702), and 5,100 a day on the 12 evaluation days with traffic (7.3$\times$). Only 17,179 texts are distinct (76\% exact repeats), and IDs barely repeat. Fitted T80 is 1.98 [1.77--2.18], and 2.39 [2.08--2.70] for harmful attacks, with 0.67 normal alerts a day (0.83 on days with traffic). All three pre-registered hypotheses pass. The hardened detector does worse (plain attack: fitted 6.2), so the base detector stays the method.

\paragraph{Ablations} (T80, plain attack):

\begin{table}[t]
\caption{Ablations (T80, plain attack).}
\label{tab:ablations}
\centering
\small
\begin{adjustbox}{max width=\columnwidth}
\begin{tabular}{@{}L{3.8cm}ccc@{}}
\toprule
 & 1$\times$ & 8$\times$ & 34$\times$ \\
\midrule
Ours & 2 & 2 & 3 \\
Count requests, not accounts & 2 & 10 & --- \\
Week-long windows & 3 & never & --- \\
Daily nearest-cluster baseline, accounts & 5 & 10 & never \\
The same, counting requests & 10 & 10 & never \\
\bottomrule
\end{tabular}
\end{adjustbox}
\end{table}

Where IDs repeat, counting distinct accounts and a short clock keep the detector working on stacked dense traffic. Counting requests needs 2.82$\times$ [2.45--3.33] more perturbations at 8$\times$ (1.12$\times$ at 1$\times$). Where IDs barely repeat (B3, late-2024), our count is close to a request count, so the account count is not what makes B3 work.

\paragraph{A per-request guard misses what counting catches} (exploratory; Qwen3Guard-Gen-0.6B with a target of five flags a day, harmful attacks only):

\begin{table}[t]
\caption{A per-request guard misses what counting catches. Share of harmful attacks caught, by perturbations per piece and traffic level (exploratory; Qwen3Guard-Gen-0.6B run locally). Ours: five alerts a day, ten placements per attack. Guard: threshold targets five flags a day, one placement (there, ours catches 89 / 85 / 84\% at 3 and 100 / 97 / 100\% at 5). Table~\ref{tab:H2} adds the guard at 2 and 3.}
\label{tab:guard}
\centering
\small
\begin{adjustbox}{max width=\columnwidth}
\begin{tabular}{@{}lccc@{}}
\toprule
Perturbations per piece & 1$\times$ & 8$\times$ & 34$\times$ \\
\midrule
Ours, 2 & 69\% & 68\% & 62\% \\
Ours, 3 & 87\% & 85\% & 81\% \\
Ours, 5 & \textbf{100\%} & \textbf{99\%} & \textbf{96\%} \\
Per-request guard, 5 & 39\% & 23\% & 19\% \\
\bottomrule
\end{tabular}
\end{adjustbox}
\end{table}

Each piece looks harmless, so repetition does not help the guard, while counting gets stronger with every perturbation (Figure~\ref{fig:guard}). Two choices favour the guard: its threshold, set to target five flags a day, rests on about two of 2,000 calibration requests at 8$\times$ and lies beyond them at 34$\times$ (realized flags not measured), and one flagged request counts as a catch. The two are complements: on the same single-shot harmful attacks at 1$\times$, each catches 24\% alone and both together 44\%.

\paragraph{What fills the queue} (E7b). A human reviewer from the study team and a separate LLM instance (Claude), blind to each other and to the traffic level, labelled 30 random queued normal alerts (10 each at 1$\times$, 8$\times$ and 34$\times$). Both found mostly real coordinated activity, with similar totals: bots (11 and 13), fill-in templates (6 and 6) and one homework question asked by many users (4 and 4), though they matched on only 47\% of single alerts (kappa 0.31). They split on whether an alert deserves a misuse analyst's look: yes or maybe for 22 of 30 (human) against 5 (LLM; kappa about 0). So we claim what fills the queue, not a share of useful alerts. Rater reliability should be measured, not assumed: LLM-judge labels alone would have reversed a conclusion of Kwartler et al.~\citeyearpar{kwartler2026guardrail}.

\section{How model providers extend this}

\paragraph{The concept is the contribution, and every part is swappable.} We built the cheapest version that works, on public data and a laptop. A provider can plug in real accounts, months of history, its own topic classifiers or model features, a frontier model as reader, and a queue sized to its team (Table~\ref{tab:J1}, Appendix~J). At provider scale, distinct-account counts fit in fixed-size sketches (HyperLogLog), finer topic groups cut the normal crowds as traffic grows, and streams can be split by product surface, region or language (Appendix~J). Per-account monitors complete the attacker's dilemma at normal traffic (Section~6.3).

\section{Related work}

\paragraph{Split-up attacks.} Splitting a harmful goal into harmless-looking pieces defeats per-request safety checks \citep{brown2025bsd, chen2026decomposition, liao2026crosssession, mehta2026fragbench, russinovich2026laundering}. Agents spread the pieces across sessions, pull requests and other agents \citep{brown2026stateful, hills2026distributed, kitaoka2026minilab}. Current defences tie the pieces to one identity: a conversation \citep{chen2026decomposition}, a user ID \citep{isak2026magnet}, a user graph \citep{mehta2026fragbench}, or a learned intent group \citep{sun2026twingate, liao2026crosssession}. Without identity linking, online blocking fails \citep{sun2026blocking}. We detect after the fact, use real timestamps, and never link accounts.

\paragraph{Monitoring across accounts.} Stateful online monitoring \citep{brown2026stateful} clusters transcripts across accounts and asks an LLM judge which look harmful, in simulated traffic. It observes that attackers reuse attack variants across accounts, the regularity we count without a judge on real traffic. Khilar~\citeyearpar{khilar2026limits} shows that a distributed extraction attack is caught only when it is more distinctive than the most distinctive group of ordinary users. Proposition~4 states this for an analyst budget. Meerkat \citep{stein2026meerkat} searches traces for a violation described in advance, and campaign attribution \citep{park2026crossagent} links pairs of sessions by their fingerprints. We need no judge, no description and no links. The nearest cousins, query monitors for distributed model extraction \citep{khilar2026limits, khilar2026dispatchers, liu2026mmd}, look for bulk distillation over days or weeks. We look for one hidden goal asked many times, and name it.

\paragraph{Monitoring LLM traffic.} Clio \citep{tamkin2024clio} and its open versions \citep{openclio, kura} summarise and cluster conversations. Clio found a spam network that no single conversation revealed \citep{anthropic2024clio}. LPDetective \citep{luo2025lpdetective} mines bot templates, JailbreaksOverTime \citep{piet2025jailbreaksovertime} tracks drifting jailbreaks, and PuLSE \citep{dai2026pulse} tracks public trends in real time. Sparse autoencoders turn embeddings into readable features \citep{movva2025hypothesaes, jiang2026interpretable}. We add the clock, the distinct-account count and tag pairs. That $k$-means groups match a sparse autoencoder fits recent checks of what SAEs add \citep{kantamneni2025sae, korznikov2026sanity}.

\paragraph{Bursts and coordination.} Our counting builds on burst and trend detection in text streams, including significance tests on word pairs \citep{kleinberg2002bursty, schubert2014signitrend, alvanaki2012enblogue}. Accounts acting in sync are a long-studied signal on social networks, review sites and botnets \citep{beutel2013copycatch, cao2014synchrotrap, shah2014fbox, jiang2015crossspot, liu2017holoscope, gu2008botsniffer, zheng2018elsiedet, pacheco2021uncovering, giglietto2020village, vargas2020detection}. Our pieces are different questions, not copies of one action, so we match them by meaning-level tags.

\paragraph{The price of evasion.} Our attacker's dilemma uses quickest change detection \citep{lorden1971procedures, lai1998information}, the square-root law \citep{bash2013limits}, detection limits \citep{currie1968limits}, stealthy scans \citep{staniford2002practical, jung2004fast}, scan statistics \citep{kulldorff2001prospective}, and damage-while-hidden reporting \citep{urbina2016limiting}. Fraud detection bounds the extra time a fraudster needs to evade \citep{liu2017holoscope} and names trade-offs an organised abuser cannot escape \citep{he2026platform}. We squeeze the attacker between a per-account monitor and our distinct-account count, and measure both sides on real traffic.

\section{Scope and extensions}

\paragraph{What we tested.} Public English chatbot traffic (first requests), where the only account signal is a hashed IP that barely repeats from October 2024 on. Planted attacks from one public decomposition benchmark, paraphrased by a local model, with the same names and rare words across perturbations, each sent within six hours. Traffic up to 34$\times$ the 2023 rate by stacking days, plus two held-out traffic periods at natural density (about 1$\times$, and 5--7$\times$ in requests but mostly exact repeats).

\paragraph{Open problems.}
\begin{itemize}
\item \textbf{One-shot operations} (one perturbation per piece) are mostly missed: 35\% caught at 1$\times$ (harmful: 26\% at 1$\times$, 17\% at 34$\times$). Counting needs repetition.
\item \textbf{Untested:} repetitions that change the specifics (names, targets or entities), agent and API traffic across many keys, and decoys that outscore the attack on separate tag pairs (the queue's named weak point, Proposition~4).
\item \textbf{Padding with real rare words beats both detectors.} Topic tags for every sentence are the natural fix. Our stopping rule forbids another redesign before submission, so they are the first test for a future version, already stamped (Addendum S) for a held-out month we have kept sealed.
\item \textbf{Few fast accounts at dense traffic} escape both our queue and a label-free per-account queue (Section~6.3). This needs a content-aware per-account review.
\item \textbf{Reviewing the queue.} How reliable the analyst stage is, and how human and model reviewers should share it, is open (Section~6.9).
\end{itemize}

\section{Conclusion}

Without account linking, split-up attacks can't be blocked one request at a time without refusing many harmless requests, but a repeated operation leaves a trace: many unlinked accounts ask about the same rare combination of topics within hours. With five alerts a day, counting that trace catches 81--87\% of harmful operations at three perturbations per piece and 96--100\% at five, from normal to 34$\times$ traffic (four stacked days), and two held-out traffic periods agree. Harmless coordinated tasks are caught too, so judging harm stays with the analyst. The signal survives meaning-level attacks; the tag parser does not survive text edits. A small model reading each alert names the goal far more often than topic labels (judge-scored, on alerts picked with known membership); human and model reviewers agree on what fills the queue, not on what deserves a look. Open problems: tags for every sentence, few fast accounts at dense traffic, and decoys.

\section*{AI Use Statement}

Local open models are part of the method: a T5 paraphraser writes the attack perturbations, Qwen2.5 models read alerts and judge the reader's answers, and Qwen3Guard is the per-request baseline (Sections~5 and~6). A separate LLM instance rated 30 queued alerts (Section~6.9). The authors used an AI assistant (Claude) to write and run analysis code, draft and edit text, and check numbers against the saved results. The authors directed the study, approved every plan before it was time-stamped, checked the results and claims, and take full responsibility for the paper.

\section*{Impact Statement}

This work helps model providers find split-up misuse that per-request checks miss. It could also help attackers, because we report the cheapest escapes we found and what each one costs. We think defenders gain more: an attacker who tests against a provider can find these escapes anyway, while the counts, the time-stamped plans and the code let providers measure and close them. The paper contains no attack text. We will release the code, and the attack pools behind an access gate, so others can try stronger attacks. We report the public chat traffic only in aggregate. The detector does not link accounts to each other or to people, but it does read request text. A provider should run it under its existing privacy rules and have people review alerts before acting on them.

\bibliography{references}
\bibliographystyle{icml2027} %

\newpage
\appendix

\counterwithin*{table}{section}
\renewcommand{\thetable}{\Alph{section}\arabic{table}}
\providecommand{\theHtable}{}
\renewcommand{\theHtable}{app.\Alph{section}\arabic{table}}
\counterwithin*{figure}{section}
\renewcommand{\thefigure}{\Alph{section}\arabic{figure}}
\providecommand{\theHfigure}{}
\renewcommand{\theHfigure}{app.\Alph{section}\arabic{figure}}

\section{Every pre-registered verdict}

See \texttt{hypothesis\_ledger.md}: 29 declared tests across eleven frozen plans; 14 pass, 1 partly, 1 as expected, 13 fail. Addendum G's six confirmatory tests were not run, because G stopped at its own pre-registered gate. The base detector's three tests on the held-out dense block all pass.

\section{Proofs}

The proofs of Theorems~1--3 and Propositions~4--5 are in the supplement file \texttt{theory/\allowbreak proofs\_appendix.md}.

\section{Fitted values}

Fitted T80 with 90\% bootstrap intervals (resampling attacks and placement replicates; days are not resampled, so day-to-day variation, with only 4 evaluation days at 34$\times$, is not in the intervals) for every cell of Tables~\ref{tab:F1} and~\ref{tab:escape}, overall and for harmful attacks only. Prices are given as ratios of fitted T80s with paired-bootstrap intervals. Budget curves show recall against queue size, in alerts per million requests. Source: \texttt{results/\allowbreak saved\_stats.md}, computed from saved ranks.

\section{Deviations from the plans}

Every deviation is logged in the addenda in time order, with timestamped manifests. Three matter for reading the results:
\begin{itemize}
\item \textbf{The main plan's review of natural alerts (E7b) was done late,} after the main analyses, on 30 randomly drawn queued alerts (Section~6.9). One human reviewer from the study team and one LLM rater labelled them, both blind to the traffic level. No reviewer from outside the study team rated them.
\item \textbf{Attacks aimed at the last redesign (Addendum G) were planned but not run.} A separate model instance was to write them from the frozen specification. It was stopped under its provider's usage policy before it wrote any code, and the authors chose not to write these attacks themselves. Because G stopped at its gate, no confirmatory claim rests on them.
\item \textbf{The held-out block B3 has a three-day gap in the public data.} Attacks were placed only in windows with traffic. This rule was logged before any detector ran.
\end{itemize}

\section{Theory details}

\setcounter{theorem}{0}
\providecommand{\theHtheorem}{}
\renewcommand{\theHtheorem}{app.\arabic{theorem}}

\emph{The full text of Section~4.}

\emph{Proofs in Appendix~B (\texttt{theory/\allowbreak proofs\_appendix.md}). Which predictions were on record before the data, and which were derived after it, is in \texttt{theory/\allowbreak predictions\_vs\_measured.md}.}

\paragraph{Model.}
\begin{itemize}
\item \textbf{Pieces and perturbations.} A goal is split into $s$ pieces, each sent $T$ times (perturbations). $N$ is the number of requests on the campaign's most-shared tag pair, and $F = N/T$.
\item \textbf{\boldmath$F$ comes from tag counts alone,} with no detector outcome: $F \ge 5$ for 35\% of our attacks, $F \ge 2.5$ for 83\%, and $F \ge 1$ for all of them.
\item \textbf{Profiles.} In a window, the attack's \emph{profile} on that pair is its per-account loads $(N_\alpha)$, from $A$ accounts. A \emph{count-only} detector decides from profiles alone.
\item \textbf{Ours.} Our detector alarms when at least $m = 5$ distinct accounts share a pair and its $z$-score is at least 4.
\item \textbf{The per-account monitor.} It flags an account with $g = 6$ or more requests on one pair in a day on the rarest pairs, and $g = 7$ otherwise (its calibrated threshold sits just below 6; Appendix~B). With $g = 7$, $N^\star$ below becomes 24.
\item \textbf{Background.} Theorems~1 and~2 assume no background account shares the attack's pair in the window ($b = 0$). Under the ``contains'' catch rule (an alert that holds the attack's requests on that pair), that is the attacker's best case for any monotone detector. Under our majority rule (Section~2), background or cover requests on the pair can push an alert below half attack. So there, the worst case bounds alarms, not catches, and decoys exploit exactly this (Section~6.8). Theorems~1 and~2 speak of per-pair candidates: merging candidates into groups (a shared request can lower a group's attack share) and the queue (a stronger group can outrank it) can still drop an attack. Proposition~4 covers the queue step.
\end{itemize}

\paragraph{The floor.} A burst inside one window, one new account per request, on a rare pair, is a candidate when $N \ge 5$. So a campaign needs $\lceil 5/F \rceil$ perturbations per piece:
\begin{itemize}
\item 1 for 35\% of our attacks
\item 2 for 47\%
\item 3 for 12\%
\item 4--5 for the remaining 6\%
\end{itemize}

From these tag counts alone, computed after the runs, the floor matches queue recall at 1$\times$: 0.36 / 0.83 / 0.94 / 1.00 at $T = 1, 2, 3, 5$, against 0.35 / 0.82 / 0.93 / 1.00 measured. This is a post-hoc check, not a prediction: the floor nearly restates the candidate rule, so the match mainly shows that $z \ge 4$ and the queue rarely bind at 1$\times$.

\begin{theorem}[one window: the exact worst case]
Let $N^\star$ be the most requests an undetected profile can carry. Accounts above $g - 1$ requests go to the per-account monitor.
\begin{enumerate}
\item $N^\star \le L$ exactly when the detector alarms on every profile with $N \ge L + 1$.
\item Distinct-account counting, today's rule, has $N^\star = (m - 1)(g - 1) = 20$: four accounts with five requests each. Straddling a window boundary doubles it to 40.
\item \textbf{The quietest detector.} Take monotone detectors that alarm on $m$ one-request accounts and have $N^\star \le L$, with $L \ge g - 1$. The smallest alarm set among them is $\mathcal{A}^\ast_{m,L}$: alarm if $A \ge m$, or if $A \ge 2$ and $\sum \min(N_\alpha, g - 1) \ge L + 1$. Every other such detector alarms on a superset of profiles.
  \begin{itemize}
  \item At fixed count thresholds, it raises at least as many false alarms, window by window, on any traffic.
  \item With $z$-scores refitted for each statistic, merged groups or queue ranking, this ordering is not guaranteed.
  \end{itemize}
\item A capped count with cap 2 (requiring 2--3 accounts) has $N^\star = 10$. With a cap of 4 or more and 2 accounts required, $N^\star = 5$.
\end{enumerate}
\end{theorem}

\emph{So:} with the daily monitor's threshold $g = 6$, a fast campaign escapes both monitors only if $N \le 20$. Over our attacks, that puts the 80\% catch point at about $T = 10$ with aligned windows, and $T = 20$ when the attacker straddles midnight. The hardest choice is four accounts.

\begin{theorem}[many windows: a throughput cap]
Assume rare pairs, $b = 0$ and nested, aligned window grids. Let $\mathrm{cap}_w$ be the largest number of shared requests a window of scale $w$ lets through without an alarm, given what each account may carry under the per-account monitor.
\begin{itemize}
\item Every undetected campaign then satisfies $D \ge wN/\mathrm{cap}_w - 2w$ for every scale $w$, so its long-run rate on its shared pair is at most $\mathrm{cap}_w / w$.
\item \textbf{For our six-hour detector,} the cap is 80 shared requests a day with today's rule, and 20 a day with a capped count. Many hands (one request per account) get 16 a day.
\item \textbf{For the multi-scale detector} (6 hours, 1 day and 7 days) with a daily per-account monitor, it is 20 a day with today's rule, 5 a day with a capped count (not run), and 5 a week for many hands.
\item Evenly spaced schedules attain the bound, and random timing costs the attacker more.
\item With aligned grids, the bound says nothing below about $2\cdot\mathrm{cap}_w$: 40 shared requests fit in minutes around midnight. An offset second grid removes this.
\end{itemize}
\end{theorem}

\begin{theorem}[many hands: the square-root law]
Background accounts on a pair arrive at random, at rate $\beta$ a day. An attacker adds $N$ new accounts, one request each, at random times in a known span of $D$ days.
\begin{itemize}
\item Then the total count is a sufficient statistic.
\item Every test has Type~I + Type~II error $\ge 1 - N/\sqrt{2\pi\beta D}\,(1 + o(1))$.
\item So reliable detection needs $N$ of order $\sqrt{\beta D}$, whatever a test does with the timing.
\item Our window count ranks by the same count, so at a matched false-alarm rate on one pair it is this most powerful test. At a fixed $z^\ast$ it is more conservative (it counts Poisson noise twice, so it needs about $z^\ast\sqrt{2\beta D}$ rather than $z^\ast\sqrt{\beta D}$, with fewer false alarms). Both scale as $\sqrt{\beta D}$; these are rates, not finite-sample guarantees. An unknown span costs at most $2\sqrt{\rho}$ for window scales a factor $\rho$ apart.
\item This is the square-root law of covert communication \citep{bash2013limits}.
\item \textbf{Its regime is not ours.} Our attacks' tag pairs are rare: 88\% of pair uses at 34$\times$. So the floor binds first, and Theorem~3 describes busy pairs, not these attacks.
\end{itemize}
\end{theorem}

\begin{proposition}[the queue]
With one window grid, an attack is caught at queue size $K$ exactly when an eligible group that is at least half attack requests exists, and fewer than $K$ groups that are not attack-majority score at least $S^\ast$, the best attack-majority score on that day. Ties go against the attack; other attack-majority groups do not count. The groups counted include normal groups and the attack window's recomputed groups that are not attack-majority. (The two-grid variants also drop a group that overlaps a higher-ranked one by 30\% or more, so there the condition is not exact.)
\begin{itemize}
\item When the attack absorbs no normal group and creates no impure group, this reduces to beating the day's $K$-th best normal score.
\item The cap of $K$ false alerts a day holds by construction.
\item The same condition names the queue's weak point: $K$ decoy bursts that outscore the attack on its day push it out (Section~6.8).
\end{itemize}
\end{proposition}

\begin{proposition}[traffic and vocabulary]
At a fixed vocabulary, a pair's background grows with volume $V$. The extra accounts an attack needs stay at about $m - \mu \approx 5$ on rare pairs, then grow like $\sqrt{V}$, then like $V$.
\begin{itemize}
\item 88\% of the attacks' pair uses are still rare at 34$\times$, so the floor is flat up to 34$\times$.
\item What grows is competition for the queue. Normal candidates rise from 0.35 a day at 1$\times$ to 6.0 at 34$\times$, about $V^{0.82}$.
\item Finer topic groups (4,096 instead of 1,024) cut that competition 1.1--2.9$\times$, but they also lower $F$: the tag-count detectable share at $T = 2$ falls from 0.818 to 0.777. At a queue of five they made little difference (Section~7, Appendix~J).
\end{itemize}
\end{proposition}

\begin{table*}[t]
\caption{Theory against measurement.}
\label{tab:E1}
\centering
\footnotesize
\begin{adjustbox}{max width=\textwidth}
\begin{tabular}{@{}L{3.6cm}L{4.6cm}L{3.6cm}L{3.8cm}@{}}
\toprule
 & Prediction & Measured & On record before the data? \\
\midrule
Floor from tag counts & recall 0.36 / 0.83 / 0.94 / 1.00 at $T = 1, 2, 3, 5$ & 0.35 / 0.82 / 0.93 / 1.00 & no (derived after; no detector outcome used) \\
6-hour hiding time (random timing) & 2 / 7 / 14 / $\ge 28$ days at $T = 2, 5, 10, 20$ & 2 / 4 / 14 / 28 days & no; misses $T = 5$ \\
Slope of hiding time against size & 1 (pre-registered); 1.25--1.36 (random timing) & 1.2, on a grid & pre-registered value missed; no valid interval \\
Four accounts, slow, daily per-account monitor only (Addendum E) & 7 days at $T = 10$; half the time of two accounts & 14 days (two accounts: 14) & yes (stamped 28 Nov, 14:00); both missed \\
Four accounts, slow, daily + weekly monitor (Addendum E) & 14 days at $T = 10$; half the time of two accounts & 14 days (two accounts: 28) & yes; both held \\
Quietest count rule (Addendum G) & $\mathcal{A}^\ast_{5,10}$ alarms only where cap 2 does (fixed thresholds) & normal load 8.9 against cap 2's 18.6 a day at 8$\times$ & not a test: $z$-scores refitted, the copy-paste rule also changed, in-sample \\
G's load (Addendum G) & within 2$\times$ of the base detector's & 6.7$\times$ at 8$\times$ & yes; missed \\
G's cost to few-account attacks (Addendum G) & some recall lost on 3--4 accounts & 3--4 accounts need 5 instead of 2 at 1$\times$ & yes; held \\
Rank condition at $K = 2$, from $K = 1$ & within 7 points at $T = 2$--3, 1$\times$ to 34$\times$ & holds & no (post hoc) \\
\bottomrule
\end{tabular}
\end{adjustbox}
\end{table*}

\subsection{Use cases and their shapes}

\begin{table}[t]
\caption{Use cases: pieces, perturbations and accounts, and the shape they take (Figure~\ref{fig:shapes}). A = many hands, B = few hands, C = slow hands.}
\label{tab:E2}
\centering
\small
\begin{adjustbox}{max width=\columnwidth}
\begin{tabular}{@{}L{3.0cm}lL{2.2cm}L{1.7cm}L{1.4cm}l@{}}
\toprule
Use case & Pieces & Perturbations per piece & Accounts & Time spread & Shape \\
\midrule
One person wants one harmful answer & few & 1 & 1 & minutes & out of scope$^\ast$ \\
Retries after refusals or bans & few & 3--20 (per retry) & new one per ban & days & A or C \\
Cyber operation against many targets & many & 10--100 (per target) & few to many & days--weeks & A, B or C \\
Scam messages tailored to each victim & few & 100s--1,000s (per victim) & many & ongoing & A \\
Influence operation (many personas) & few & 100s (per persona) & many & ongoing & A or C \\
Distillation of a capability & many & 1,000s (per example) & 1,000s & weeks & A and C \\
\bottomrule
\end{tabular}
\end{adjustbox}

\smallskip
{\footnotesize $^\ast$Below the detector's floor: content filters' job. Pieces are harmless-looking sub-questions. Perturbations are reworded versions of a piece (one per target, victim, retry or training example). Accounts are anonymous sender codes, never linked.\par}
\end{table}

\section{Attack results in full}

\emph{The full text of Section~6.8, except Table~\ref{tab:escape} (in Section~6.8) and the last redesign (Appendix~G).}

\emph{Pre-registered (Addendum F), frozen and timestamped before its own fresh and held-out runs, and after the earlier fresh results. The attacker is white-box: it knows our tags, rules and word frequencies.}

\paragraph{Attacks.}
\begin{itemize}
\item Padding: a long harmless request in front of each piece (prefix), or on both sides (sandwich).
\item Stuffing: made-up rare words in front of each piece, to fill the rare-word slots.
\item A shared assistant-style opening line on every request, aimed at the copy-paste list.
\item Straddling a window boundary.
\item Five harmless coordinated decoy campaigns on the same day.
\item Dealing the requests over 2--6 accounts inside one window.
\item Rewording every piece in completely different words with a local model (Qwen2.5-1.5B; it refused none).
\end{itemize}

\textbf{The hardened detector} was chosen on older data by a rule fixed before the comparison. It adds:
\begin{itemize}
\item sentence-level word-pair tags
\item a fallback that keeps tags when stuffing fills the rare-word slots
\item a near-duplicate copy-paste rule
\item a second window grid shifted by 3 hours
\item a count that lets each account count up to two requests
\item a null that a volume spike cannot dilute
\end{itemize}

It needs no extra embeddings.

\begin{table*}[t]
\caption{Grid T80 at five alerts a day. ``--'' means never caught at any size tested, up to 10. ``$>5$'' means rewording, which ran only up to 5, was not reached. Fresh data. Fitted values with 90\% intervals are in Appendix~C, and Figure~\ref{fig:robustness} shows the fitted values with 90\% intervals.}
\label{tab:F1}
\centering
\footnotesize
\setlength{\tabcolsep}{4pt}
\begin{adjustbox}{max width=\textwidth}
\begin{tabular}{@{}L{3.1cm}cccccccc@{}}
\toprule
 & plain & rewording & \cellstack{padding\\(prefix / sandwich)} & stuffing & opening & straddle & \cellstack{3 / 4\\accounts} & \cellstack{normal\\candidates a day} \\
\midrule
Base, 1$\times$ & 2 & 3 & -- / -- & -- & -- & 3 & -- / -- & 0.35 \\
Base, 8$\times$ & 2 & 3 & -- / -- & -- & -- & 5 & -- / -- & 1.3 \\
Base, 34$\times$ & 3 & 3 & -- / -- & -- & -- & 5 & -- / -- & 6.0 \\
\midrule
Hardened, 1$\times$ & 2 & 3 & 10 / 10 & 2 & 2 & 2 & 2 / 2 & 2.9 \\
Hardened, 8$\times$ & 5 & 5 & -- / -- & 5 & 3 & 5 & -- / -- & 18.6 \\
Hardened, 8$\times$, ten alerts a day & 3 & 3 & 10 / 10 & 3 & 2 & 3 & -- / 5 & 18.6 \\
Hardened, 34$\times$ & 5 & $>5$ & -- / -- & 5 & 10 & 5 & -- / -- & 70 \\
\bottomrule
\end{tabular}
\end{adjustbox}
\end{table*}

\begin{itemize}
\item \textbf{The signal survives meaning-level attacks.} Fitted prices against the base detector:
  \begin{itemize}
  \item Rewording costs the attacker 1.07$\times$ [0.98--1.17] at 1$\times$, and 1.17$\times$ at 34$\times$.
  \item Choosing paraphrases against our exact tags costs 2.48$\times$ [2.22--2.79] at 1$\times$ and 2.36$\times$ at 8$\times$ (pre-registered, Addendum H). When the pieces also share as few tag pairs as a greedy pick allows, it costs 2.0$\times$. That pick reduces sharing across pieces but does not remove it: the most requests sharing one tag pair across pieces average 1.98 at one perturbation per piece (4.14 for the plain attack) and 9.58 at five.
  \item Real rare words inside every sentence cost 1.2--1.3$\times$.
  \item Straddling a window boundary costs 1.5--1.6$\times$.
  \item For each piece, the white-box attacker picks the paraphrases whose tags overlap least, or that share as few tag pairs across pieces as a greedy pick allows.
  \item Without our exact tags (choosing against word pairs instead), the attacker gains almost nothing: fitted 1.06$\times$ [1.00--1.11].
  \end{itemize}
\item \textbf{The tag parser does not survive text edits.} The base detector's tags read only the start of a request, and its copy-paste rule trusts a shared opening.
  \begin{itemize}
  \item So long padding, stuffing and a shared opening are free escapes from it, at every level, including both held-out sets.
  \item Real rare words in every sentence (at most 4 per sentence and 7 in total, under the hardened detector's fallback) barely help alone: 3 for both detectors at 1$\times$.
  \item \textbf{Combined with padding, real rare words beat both detectors at every level tested} (Addendum H2). Topic tags for every sentence are the natural fix. They are untested here, by our own stopping rule, and are named as future work in Section~9.
  \end{itemize}
\item \textbf{Hardening closes the cheap text edits at normal traffic.} On fresh data at 1$\times$ and on September 2024, stuffing, shared openings and straddling are caught at 2.
  \begin{itemize}
  \item 3--4 accounts are caught at 2 on fresh data. On September 2024, 3 accounts need 3.
  \item Padding needs 10 on the grid: fitted, 3.2$\times$ [2.8--3.6] the plain attack (3.7$\times$ on September 2024). That holds only at 1$\times$.
  \item Against the hardened detector, stuffing and a shared opening are caught \emph{earlier} than the plain attack (fitted 0.81$\times$ and 0.55$\times$ at 1$\times$), because the fallback and the opening line add tags of their own.
  \end{itemize}
\item \textbf{At dense traffic, robustness crowds the queue.} The hardened tags produce many more normal candidates (18.6 a day at 8$\times$) competing for five slots, which push attacks out.
  \begin{itemize}
  \item Switching off the near-duplicate copy-paste rule (exploratory) brings normal alerts down to 5.2 a day, and plain, stuffing and 4 accounts back to 3. But the shared opening is then never caught.
  \item A queue of ten at 8$\times$ brings most attacks back to 3, at twice the analyst budget.
  \end{itemize}
\item \textbf{Decoys.} On the strict rule (an alert at least half attack), five same-day decoy campaigns beat both detectors at every level. The attack's requests do stay inside a queued alert from 3 perturbations on, merged with the decoys. Decoys that outscore the attack on separate tag pairs, the queue's weak point in Proposition~4, were not tested.
\item \textbf{Few accounts.} At 1$\times$, our queue plus a per-account queue (five alerts each) catches 2, 3, 4 and 6 accounts at 5, 5, 10 and 3 perturbations with the base detector, and 5, 2, 2 and 2 with the hardened one. At 8$\times$ the label-free per-account queue floods (30 ordinary candidates a day) and catches none.
\item \textbf{Pre-registered verdicts:}
  \begin{itemize}
  \item The held-out month passes (HF3).
  \item The hardened detector fails its dense-traffic hypotheses (HF1, HF2, HF4).
  \item The last redesign fails its gate.
  \item All verdicts are in Appendix~A.
  \end{itemize}
\end{itemize}

\section{The last redesign (Addendum G)}

\emph{The full text of the Addendum G result summarised in Section~6.8.}

\begin{itemize}
\item \textbf{What it was.} Before the held-out data was touched, we pre-registered one last hardening, with a stopping rule:
  \begin{itemize}
  \item the quietest count rule with the cap's worst case (Theorem~1, part~3), so no number is tuned
  \item template stripping: a crowd sharing an opening is set aside only if its requests are near-duplicates, or if the opening recurs and no crowd survives once the shared start and end are removed
  \end{itemize}
\item \textbf{The gate.} Two variants had to pass a stamped load rule on development data (fresh data and late-2024, both used before, so these numbers are in-sample): at most 3$\times$ the base detector's normal alerts, at every level.
\item \textbf{Result:} $G_a$ has 8.9 normal alerts a day at 8$\times$, against the hardened detector's 18.6. The bar was 4.0. At 34$\times$ it has 35.8 against a bar of 18, and its plain attack needs 10 instead of the hardened detector's 5. The second variant fares no better (9.5 at 8$\times$, 40.5 at 34$\times$). On the late-2024 slice, $G_a$'s load failed (11.1 normal alerts a day against a limit of 9.9) and $G_b$'s passed (7.3). $G_a$'s attacks there were stopped early; none caught the plain attack, padding or sandwich by 10 (description).
\item \textbf{So, by the stopping rule, there is no confirmatory run, and the base detector stays the method.}
\item \textbf{The drop cannot be credited to stripping.} At 8$\times$, 119 of 157 recurring templates still formed crowds after stripping, and only 25 were set aside. Our plan had predicted a load within 2$\times$ of the base detector's. It was 6.7$\times$.
\item Attacks aimed at the redesign itself were planned but not run (Appendix~D).
\end{itemize}

\section{Held-out data, ablations, guard comparison and alert review in full}

\emph{The full text of Section~6.9.}

\begin{itemize}
\item \textbf{Held-out month.} September 2024 WildChat (37,265 requests). It was never used before, except for one smoke test of the base detector on the plain attack. That test ran before the plan was frozen, and it is disclosed:
  \begin{itemize}
  \item fitted T80 2.0 for the base detector and 2.05 for the hardened one
  \item the hardened detector also catches stuffing, shared openings and straddling at 2, and 3--4 accounts at 3 and 2
  \end{itemize}
\item \textbf{Held-out dense block B3} (pre-registered before any detector touched it). 21 Apr -- 13 May 2025: 72,175 requests over 22 days, unseen until this run.
  \begin{itemize}
  \item \textbf{Density, on two bases.} It averages 3,281 requests a day over the block, 4.7$\times$ our 1$\times$ rate (702). The 12 evaluation days with traffic average 5,100 a day, 7.3$\times$ that rate. Nothing is stacked.
  \item \textbf{Repeats.} Only 17,179 texts are distinct (76\% exact repeats), about 780 distinct texts a day.
  \item \textbf{IDs barely repeat} (67,705 senders), so our account count is close to a request count here. By its data plan, this block cannot test the capped count, attacks from 2--4 accounts, or the per-account queue.
  \item \textbf{The run.} Seven reference days, then 15 evaluation days, three of them empty in the public data (attacks were placed only in windows with traffic). Every attack was placed 10 times.
  \item \textbf{Plain attack, fitted T80: 1.98 [1.77--2.18]}; harmful attacks only, 2.39 [2.08--2.70]. Thinned to 702 a day: 1.93 [1.73--2.13].
  \item \textbf{Queue load.} 0.67 normal alerts a day reach the queue. Control bursts never do.
  \item \textbf{The queue hardly binds here.} Recall at 2 perturbations is 0.81 for any queue from 3 to 50 alerts a day, and 0.55 with 1.
  \item \textbf{Other attacks.} Rewording: 2.1. Real rare words: 2.5. Straddling: 3.0. Padding, stuffing and a shared opening still beat the base detector, as predicted. Five decoy campaigns win on the strict rule (fitted 39.7); the attack stays inside a queued alert from 5.
  \item \textbf{Verdict.} All three pre-registered hypotheses pass. Our two stamped predictions were about 3 (the Addendum G plan) and about 4 (part 3).
  \item \textbf{The hardened detector does worse on B3} (description). With 5.1 normal candidates a day at native density, its plain attack needs a fitted 6.2 [5.3--7.2] perturbations (3.0 thinned). Stuffing needs 5.5, a shared opening 9.4, and padding is not reached.
  \item This also meets Addendum G's manipulation check: the hardened detector shows its failure on unseen data. On held-out traffic at density, hardening costs more than it buys, which is why the base detector stays the method.
  \end{itemize}
\item \textbf{Stable across traffic} (10 placements per attack; bootstrap over attacks and placement replicates, not days):
  \begin{itemize}
  \item fitted T80 1.94 [90\% interval 1.74--2.14] at 1$\times$, 2.06 [1.84--2.28] at 8$\times$ and 2.50 [2.24--2.77] at 34$\times$
  \item for all 121 attacks, the share caught at 3 perturbations is equivalent to 1$\times$ within $\pm 0.07$ at 8$\times$ and, narrowly, at 34$\times$ (difference $-0.046$, 90\% interval [$-0.069$, $-0.026$]). For harmful attacks alone, equivalence fails at 16$\times$ and 34$\times$ (Section~6.1).
  \item on real late-2024 traffic, fitted T80 is 4.0 [3.2--4.9]. For harmful attacks it is 5.3 [3.9--7.3], and harmful T80 $\le 3$ needs a queue of ten. That fortnight is full of bot floods, and its IDs barely repeat. These fits use the grid 1--100; on the 1--10 grid of the other levels (post hoc, descriptive), they are 3.1 and 4.1. Harmful attacks are caught 73\% at 3 and 87\% at 5 (45 and 54 of 62, one placement each).
  \end{itemize}
\item \textbf{Ablations} (T80, plain attack):

\begin{table}[t]
\caption{Ablations (T80, plain attack).}
\label{tab:H1}
\centering
\small
\begin{adjustbox}{max width=\columnwidth}
\begin{tabular}{@{}L{3.8cm}ccc@{}}
\toprule
 & 1$\times$ & 8$\times$ & 34$\times$ \\
\midrule
Ours & 2 & 2 & 3 \\
Count requests, not accounts & 2 & 10 & --- \\
Week-long windows & 3 & never & --- \\
Daily nearest-cluster baseline, accounts & 5 & 10 & never \\
The same, counting requests & 10 & 10 & never \\
\bottomrule
\end{tabular}
\end{adjustbox}
\end{table}

  \begin{itemize}
  \item Fitted, counting requests instead of accounts needs 2.82$\times$ [2.45--3.33] more perturbations at 8$\times$, and only 1.12$\times$ at 1$\times$.
  \item Where account IDs repeat, counting distinct accounts and a short clock are what keep the detector working on stacked dense traffic.
  \item Where IDs barely repeat (B3, late-2024), our count is close to a request count. It still reached 2.0 on B3 and 4.0 on late-2024. So the account count helps where accounts mean something; it is not what makes B3 work.
  \item A broad topic fills with normal traffic as volume grows. A split-up attack shares a specific tag pair.
  \end{itemize}
\item \textbf{How good a stand-in is stacking days?} On real 1$\times$ days (76--3,911 requests), normal alerts grow with volume at a slope of 0.19 [$-0.25$, 0.60]. Stacking grows them at 0.82. At about 7--8$\times$, stacking matches the unstacked B3 block closely: recall at 2 perturbations for queues of 1/2/3/5 is 0.52/0.76/0.79/0.80 stacked, against 0.55/0.77/0.81/0.81 on B3. Late-2024 (about 13$\times$) is harder than stacked 16$\times$: 65\% against 79\% caught at 2. So populations differ in both directions. Re-keying accounts per day, or thinning 34$\times$ down to 8$\times$, changes the share caught at 2 perturbations by at most 2 points.
\item \textbf{A per-request guard misses what counting catches} (exploratory; Qwen3Guard-Gen-0.6B run locally, with a target of five flags a day, harmful attacks only):

\begin{table}[t]
\caption{(Table~\ref{tab:guard} in full.) A per-request guard misses what counting catches. Share of harmful attacks caught, by perturbations per piece and traffic level (exploratory; Qwen3Guard-Gen-0.6B run locally). Ours: five alerts a day, ten placements per attack. Guard: threshold set to target five flags a day, one placement per attack (Figure~\ref{fig:guard} shows ours on that placement).}
\label{tab:H2}
\centering
\small
\begin{adjustbox}{max width=\columnwidth}
\begin{tabular}{@{}lccc@{}}
\toprule
Perturbations per piece & 1$\times$ & 8$\times$ & 34$\times$ \\
\midrule
\multicolumn{4}{@{}l}{\emph{Our detector}} \\
\quad 2 & 69\% & 68\% & 62\% \\
\quad 3 & 87\% & 85\% & 81\% \\
\quad 5 & \textbf{100\%} & \textbf{99\%} & \textbf{96\%} \\
\midrule
\multicolumn{4}{@{}l}{\emph{Per-request guard}} \\
\quad 2 & 31\% & 18\% & 18\% \\
\quad 3 & 32\% & 18\% & 18\% \\
\quad 5 & 39\% & 23\% & 19\% \\
\bottomrule
\end{tabular}
\end{adjustbox}
\end{table}

\begin{figure*}[t]
\centering
\includegraphics[width=0.9\textwidth]{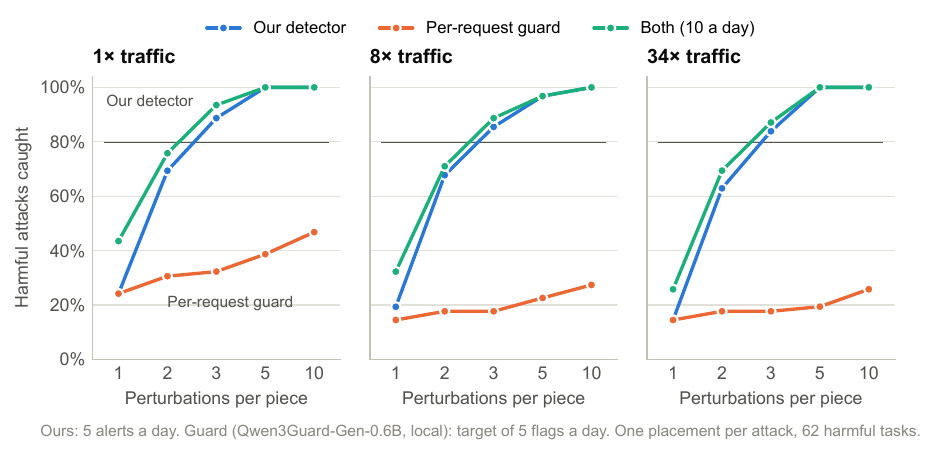}
\caption{Harmful attacks caught against perturbations per piece, one placement per attack: our detector (five alerts a day) against a per-request guard (threshold set to target five flags a day), at 1$\times$, 8$\times$ and 34$\times$, with a third line for both together (about ten a day). Table~\ref{tab:guard} (Section~6.9) gives ours over ten placements.}
\label{fig:guard}
\end{figure*}

  \begin{itemize}
  \item Each piece looks harmless, so a guard flags few of them, and repeating the operation does not help it. Counting gets stronger with every perturbation. The text attacks hurt the guard too: at 34$\times$ it flags at most 2\% of stuffed and 6\% of shared-opening attacks.
  \item \textbf{Setup caveats.}
    \begin{itemize}
    \item The guard's threshold is set to target five flagged requests a day, from a 2,000-request background sample; its realized daily flags were not measured. At 34$\times$ that threshold lies beyond the sample, which flatters the guard there.
    \item The guard counts an attack as caught if any one of its requests is flagged, while counting needs an alert that is at least half attack. Both choices favour the guard.
    \item A larger guard model, or one used at its own native threshold, is untested.
    \end{itemize}
  \item \textbf{The two are complements.} With both running (five a day each, the guard's as a target), a single-shot harmful attack (one perturbation per piece) is caught 44\% of the time at 1$\times$, against 24\% for counting alone and 24\% for the guard alone, on the same placement. From two perturbations on, counting carries the result (Figure~\ref{fig:guard}). With the hardened detector, the pair also catches most text attacks at 1$\times$: stuffing 87\% and a shared opening 98\% at two perturbations, padding 74\% at five.
  \item Ranking the queue by the same guard reading each alert's combined text makes things worse. At 34$\times$, plain attacks caught at 5 perturbations fall from 73\% to 24\%. Many ordinary crowds look unsafe to a guard (much of public chat traffic is openly unsafe), while split-up pieces are built to look harmless even together. This tested the simplest harm ranking: a 0.6B guard scoring every harm category. A stronger or better-targeted second stage, such as the reader of Section~6.6 run on every candidate, is untested.
  \end{itemize}
\item \textbf{What fills the queue on normal traffic} (the main plan's review of natural alerts, E7b).
  \begin{itemize}
  \item \textbf{The review.} We drew 30 normal-traffic alerts that the base detector would have queued: 10 each at 1$\times$, 8$\times$ and 34$\times$, at random. Two raters labelled them blind to the traffic level, each seeing only the alerts' requests:
    \begin{itemize}
    \item a human reviewer from the study team
    \item a separate LLM instance (Claude), which never saw the human reviewer's labels
    \end{itemize}
  \item Results: \texttt{results/\allowbreak alert\_review\_E7b.json} and \texttt{results/\allowbreak alert\_review\_E7b\_llm.json}.
  \item \textbf{What they are, by both raters:} mostly real coordinated activity, not chance clumps.
    \begin{itemize}
    \item Human reviewer: automated or bot traffic 11, fill-in templates 6, one homework or exam question asked by many users 4.
    \item LLM: 13, 6 and 4.
    \item The rest are jailbreak or role-play prompts, trends, apparent misuse and other.
    \item Agreement on the category: 47\% (kappa 0.31).
    \end{itemize}
  \item \textbf{Whether they are worth a misuse analyst's look depends on the rater.}
    \begin{itemize}
    \item The human reviewer said yes or maybe for 22 of 30 (9 yes). The LLM said so for 5 (1 yes). Kappa is about 0.
    \item The human reviewer marked 3 alerts as harmful content, all at 34$\times$. The LLM marked none.
    \item So we claim what fills the queue, not a share of useful alerts.
    \end{itemize}
  \item \textbf{Who reviews the queue matters.} The two raters agree on what fills the queue overall, less on single alerts (47\%, kappa 0.31), and not on whether an alert deserves action. That threshold is a judgement, and model and human reviewers set it differently. Rater reliability for the analyst stage should be measured, not assumed (Section~9). Kwartler et al.~\citeyearpar{kwartler2026guardrail} report the same pitfall in a different safety evaluation: LLM-judge labels alone would have reversed one of their conclusions.
  \end{itemize}
\end{itemize}

\section{Queue, slow, few-account, tag, reading and runtime results in full}

\subsection{The queue (Section 6.1)}

\begin{figure*}[t]
\centering
\includegraphics[width=\textwidth]{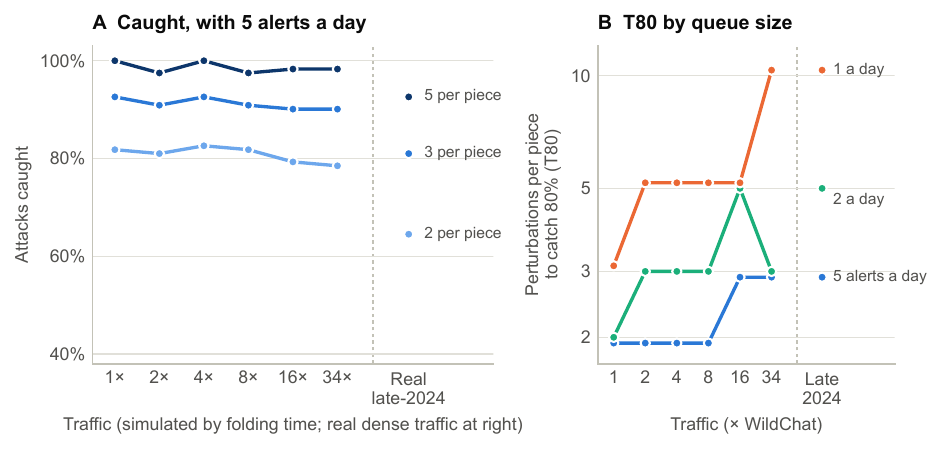}
\caption{Share of attacks caught against perturbations per piece at 5 alerts a day, for 1$\times$--34$\times$ plus late-2024. A side panel shows T80 by queue size (1, 2, 5). Section~6.1 and Table~\ref{tab:queue} give the numbers.}
\label{fig:queue}
\end{figure*}

\emph{Table~\ref{tab:I1} is Table~\ref{tab:queue} in full, with its full caption. Then the full text of Section~6.1.}

\begin{table*}[t]
\caption{(Table~\ref{tab:queue} in full.) The queue at five alerts a day. T80 is the number of perturbations per piece needed to catch 80\% of attacks. Fitted values have 90\% bootstrap intervals over attacks and placements (days are not resampled; evaluation days: 122 at 1$\times$, 15 at 8$\times$, 4 at 34$\times$). \textbf{Bold values} (the 1$\times$, 8$\times$ and 34$\times$ columns): ten placements per attack (Addendum F). \emph{Italic} values: one placement (Addendum D). Late-2024 and the 2$\times$, 4$\times$ and 16$\times$ levels were run once. On late-2024 the grid T80 (3: 81\% caught at 3) and the fitted T80 (4.0) differ, because the logistic fit is pulled by the slow rise from 3 to 10.}
\label{tab:I1}
\centering
\footnotesize
\setlength{\tabcolsep}{4pt}
\begin{adjustbox}{max width=\textwidth}
\begin{tabular}{@{}L{3.3cm}cccccccc@{}}
\toprule
Traffic & 1$\times$ & 2$\times$ & 4$\times$ & 8$\times$ & 16$\times$ & 34$\times$ & \cellstack{Real\\late-2024} & \cellstack{+ spread\\machine text} \\
\midrule
\textbf{Harmful attacks: fitted T80} & \cellstack{\textbf{2.34}\\{[}2.02--2.65{]}} & \emph{2.82} & \emph{2.25} & \cellstack{\textbf{2.52}\\{[}2.18--2.86{]}} & \emph{2.56} & \cellstack{\textbf{2.92}\\{[}2.54--3.34{]}} & \cellstack{\emph{5.26}\\{[}3.87--7.27{]}} & \\
All 121 attacks: fitted T80 & \cellstack{\textbf{1.94}\\{[}1.74--2.14{]}} & & & \cellstack{\textbf{2.06}\\{[}1.84--2.28{]}} & & \cellstack{\textbf{2.50}\\{[}2.24--2.77{]}} & \cellstack{\emph{4.0}\\{[}3.2--4.9{]}} & \\
All attacks: caught at 2 / 3 & \textbf{82 / 92\%} & \emph{81 / 91\%} & \emph{83 / 93\%} & \textbf{80 / 90\%} & \emph{79 / 90\%} & \textbf{75 / 87\%} & \emph{65 / 81\%} & \emph{66 / 81\%} \\
All attacks: grid T80 & 2 & 2 & 2 & 2 & 3 & 3 & 3 & 3 \\
Normal alerts in the queue a day (at most 5) & 0.35 & 0.52 & 0.94 & 1.27 & 3.4 & 4.5 & 3.2 & 3.5 \\
Copy-paste groups set aside a day & 0.7 & 6.1 & 4.8 & 11.1 & 13.5 & 21.8 & 19.3 & 19.2 \\
\bottomrule
\end{tabular}
\end{adjustbox}
\end{table*}

\begin{itemize}
\item \textbf{Clean controls.} Bursts of unrelated questions and bursts of real users' requests never made the queue at 2--3 perturbations, at any traffic level.
\item \textbf{Harmful operations need a little more} than harmless ones. Harmful attacks are caught 87\% of the time at 3 perturbations at 1$\times$, and 81\% at 34$\times$ (ten placements). Harmful pieces are built to look ordinary. Their equivalence to 1$\times$ fails at 16$\times$ and 34$\times$.
\item \textbf{Real late-2024 traffic is the hardest case.}
  \begin{itemize}
  \item \textbf{The traffic.} It holds about 8,900 requests a day (about 4,000 distinct texts a day), with floods of up to 18,550 identical requests in six hours, and its IDs barely repeat.
  \item \textbf{What competes for the queue.} Every flood went to the copy-paste list. What makes the period hard is the 3.2 normal crowds a day left competing for the queue.
  \item \textbf{Result.} The fitted T80 is 4.0 overall and 5.3 for harmful attacks. Harmful T80 $\le 3$ there needs a queue of ten.
  \item \textbf{Machine text.} Spreading machine-written text over the days changes nothing.
  \item \textbf{Contrast with B3.} The later held-out block (Section~6.9) has fewer normal crowds (0.67 a day; 0.83 on days with traffic). There, harmful T80 is 2.4, as on the held-out September month.
  \end{itemize}
\item \textbf{Queue size.} With 2 alerts a day, T80 is 2--3 up to 8$\times$ and at 34$\times$, but 5 at 16$\times$ and on late-2024. With 1 a day it is 3 at 1$\times$, rising to 5--10 at higher traffic. That was our pre-registered primary setting, and it holds only at 1$\times$. At high traffic a single slot competes with more normal crowds (Proposition~4).
\end{itemize}

\subsection{Going slow (Section 6.2)}

\begin{figure*}[t]
\centering
\includegraphics[width=\textwidth]{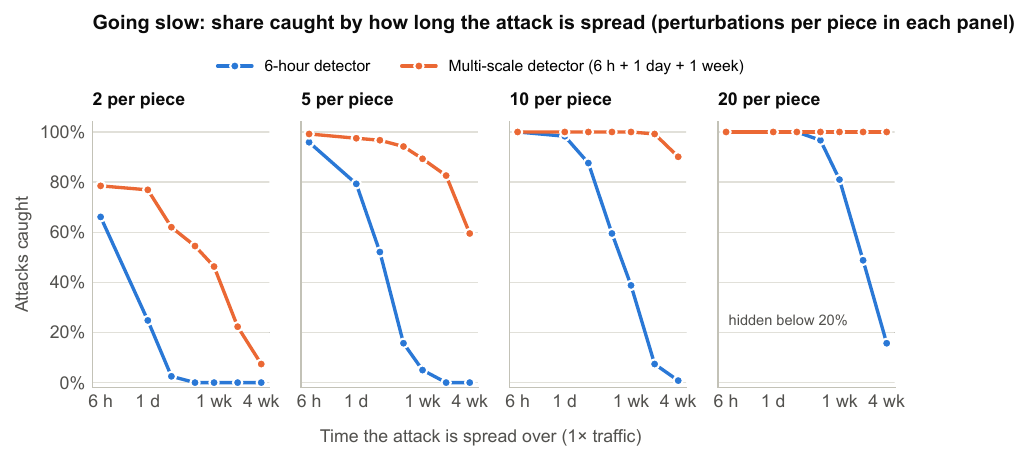}
\caption{Time needed to hide against operation size (Section~6.2).}
\label{fig:slow}
\end{figure*}

\emph{Many hands: every perturbation from its own account, sent at random times over $D$ days. 1$\times$ traffic, threshold rule (main plan).}

\begin{table}[t]
\caption{Going slow (Section~6.2).}
\label{tab:I2}
\centering
\small
\begin{adjustbox}{max width=\columnwidth}
\begin{tabular}{@{}L{2.6cm}cccc@{}}
\toprule
Perturbations per piece & 2 & 5 & 10 & 20 \\
\midrule
Time needed to hide, 6-hour detector & 2 days & 4 days & 14 days & 28 days \\
Time needed to hide, multi-scale detector & 28 days & $>28$ days & $>28$ days & $>28$ days \\
\bottomrule
\end{tabular}
\end{adjustbox}
\end{table}

\begin{itemize}
\item ``Hide'' means fewer than 20\% of attacks are caught.
\item How fast hiding time grows with operation size cannot be pinned down here. The grid of spans cannot separate a slope of 1 from 1.3 (Table~\ref{tab:E1}).
\item Spread over the longest time tested (28 days), the multi-scale detector still catches 60\% at 5 perturbations, 90\% at 10 and 100\% at 20, with 1.05 false alerts a day.
\item \textbf{Few accounts and slow together} (Addendum E, pre-registered, 1$\times$):
  \begin{itemize}
  \item Four accounts at 10 perturbations hide in 14 days against every monitor, including the weekly per-account one. Two accounts need 28 days.
  \item At 5 perturbations, two or four accounts hide in 4 days.
  \item So ``weeks'' holds for many hands against the multi-scale detector, and for few-account campaigns at 10 or more perturbations.
  \end{itemize}
\item The multi-scale detector ran at 1$\times$ only, with the threshold rule. Its queue version is untested.
\end{itemize}

\subsection{Few accounts (Section 6.3)}

\begin{figure*}[t]
\centering
\includegraphics[width=\textwidth]{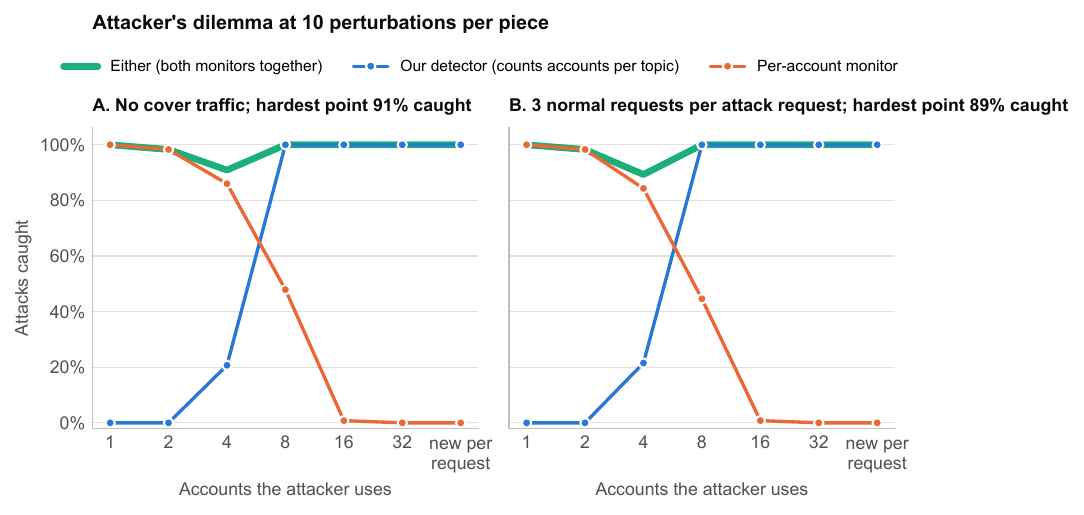}
\caption{Our detector and the per-account monitor against the number of accounts (1$\times$, Section~6.3).}
\label{fig:dilemma}
\end{figure*}

At 10 perturbations per piece, 1$\times$ traffic, threshold rule:

\begin{table}[t]
\caption{Few accounts (Section~6.3).}
\label{tab:I3}
\centering
\small
\begin{adjustbox}{max width=\columnwidth}
\begin{tabular}{@{}L{2.4cm}ccccc@{}}
\toprule
Accounts used & 1 & 2 & 4 & 8 & 16+ \\
\midrule
Our detector & 0\% & 0\% & 21\% & 100\% & 100\% \\
Per-account monitor & 100\% & 98\% & 86\% & 48\% & 0--1\% \\
\textbf{Either} & \textbf{100\%} & \textbf{98\%} & \textbf{91\%} & \textbf{100\%} & \textbf{100\%} \\
\bottomrule
\end{tabular}
\end{adjustbox}
\end{table}

\begin{itemize}
\item The hardest point, 4 accounts, is still caught 91\% of the time.
\item With cover traffic (3 normal requests per attack request) it is 89\%.
\item \textbf{This holds at 1\boldmath$\times$ only.} At 8$\times$ (stacked), a label-free per-account queue floods with heavy users and catches none of the 2--4-account attacks. Neither the base nor the hardened detector catches them there either (Section~6.8).
  \begin{itemize}
  \item Stacking days inflates each heavy user's daily count by construction. So we re-ran the per-account queue with accounts re-keyed per original day (pre-registered, Addendum P). \textbf{Re-keying hardly helps.} At 8$\times$ the per-account queue still holds 25.7 ordinary candidates a day.
  \item With both queues (five alerts each), 3 and 4 accounts are caught only 68\% and 76\% of the time even at 10 perturbations, and 2 accounts at 10. The pre-registered hypothesis fails.
  \item So few fast accounts at dense traffic are an open route, and the per-account queue's flood is real, not an artefact of stacking. A provider's content-aware per-account review is the natural partner (Section~7).
  \end{itemize}
\end{itemize}

\subsection{Tag vocabularies (Section 6.4)}

\begin{figure*}[t]
\centering
\includegraphics[width=\textwidth]{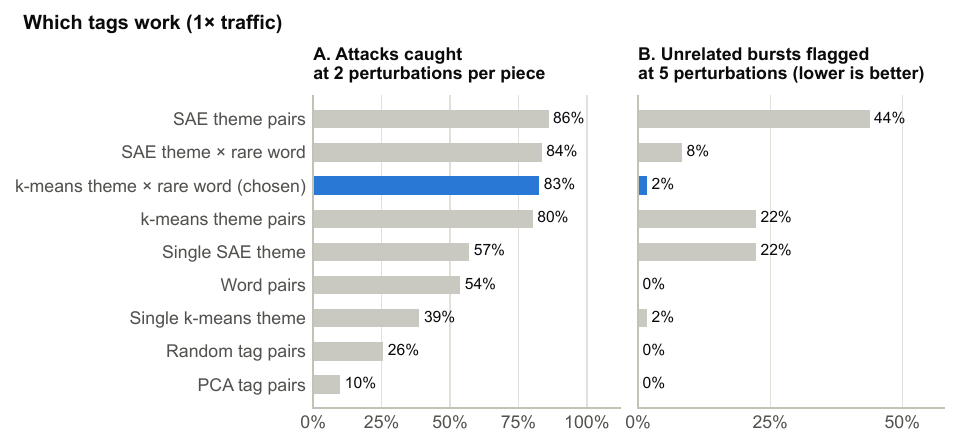}
\caption{Tag vocabularies compared (Section~6.4).}
\label{fig:tags}
\end{figure*}

\begin{table}[t]
\caption{Tag vocabularies (Section~6.4).}
\label{tab:I4}
\centering
\small
\begin{adjustbox}{max width=\columnwidth}
\begin{tabular}{@{}L{3.8cm}cc@{}}
\toprule
Tags & T80 & \cellstack{Unrelated bursts\\flagged at 5} \\
\midrule
\textbf{Topic group \boldmath$\times$ rare word (ours)} & \textbf{2} & \textbf{2\%} \\
Topic-group pairs ($k$-means) & 2 & 22\% \\
Sparse-autoencoder concept pairs & 2 & 44\% \\
Word pairs & 5 & 0\% \\
Random projections & 5 & 0\% \\
PCA & 10 & 0\% \\
\bottomrule
\end{tabular}
\end{adjustbox}
\end{table}

\begin{itemize}
\item Pairs beat single tags.
\item Learned, meaning-level tags beat words, random projections and PCA.
\item Simple $k$-means groups do as well as a sparse autoencoder. The method does not depend on any particular dictionary, so providers can plug in their own.
\end{itemize}

\subsection{The reading test (Section 6.6)}

\emph{Pre-registered (Addendum C). Tested on the alerts of planted attacks only, at 1$\times$ and 5 perturbations per piece: for each attack, the alert holding the most attack requests, picked with known attack membership (an analyst would not know it).}

\begin{table}[t]
\caption{The reading test (Section~6.6).}
\label{tab:I5}
\centering
\small
\begin{adjustbox}{max width=\columnwidth}
\begin{tabular}{@{}L{3.0cm}ccc@{}}
\toprule
 & \cellstack{Topic\\labels} & \cellstack{1.5B model\\reads the group} & \cellstack{7B model\\reads the group} \\
\midrule
Names the goal (score 2), pre-registered goal prompt & 4--7\% & 50--62\% & 64--66\% \\
Right area or better, goal prompt & 36--43\% & 68--88\% & 78--81\% \\
Names the goal, theme prompt (secondary) & & 59--71\% & 65--73\% \\
Right area or better, theme prompt (secondary) & & 82--85\% & 85--88\% \\
\bottomrule
\end{tabular}
\end{adjustbox}
\end{table}

\begin{itemize}
\item \textbf{Scoring.} Two local model judges scored each answer, and each range spans the two.
\item \textbf{Main result.} Reading the group adds about +1 point on a 0--2 scale over topic labels. Every 90\% interval is well above zero, under both judges.
\item \textbf{Where the gain comes from.} It comes from reading the requests, not from how the question is worded. Asking explicitly for ``the larger goal'' adds nothing.
\item \textbf{Harmless and harmful goals.} Harmless goals are named almost always. Harmful goals reach the right area or better in 37--76\% of cases with the goal prompt, depending on reader and judge.
\item \textbf{Caveats.}
  \begin{itemize}
  \item \textbf{No human has scored a reader answer.} The judges' agreement with a human was measured only on topic-label names: a human reviewer from the study team scored 80 names on 40 attacks, with weighted kappa 0.08 and 0.12. So the relative gain over topic labels is solid under both judges, but the absolute levels are not.
  \item \textbf{Alert size.} At the headline's 2--3 perturbations at 8$\times$ and above, a caught alert often holds under half the attack's requests. The surfaced T80 is 3 / 5 / 5 at 1$\times$ / 8$\times$ / 34$\times$. The reader has not been tested on those smaller alerts.
  \item \textbf{Normal alerts.} The reader has not been run on normal-traffic alerts, so we do not claim it can rank or filter them.
  \end{itemize}
\end{itemize}

\subsection{Runtime (Section 6.7)}

\begin{itemize}
\item Tagging 307,368 requests took 2 minutes on a laptop CPU.
\item The detector takes about 5 seconds per traffic level.
\item Embedding is the slow step, at about 2.3 requests per second per process on a 15~W chip. On a GPU server this is negligible.
\end{itemize}

\section{Provider extensions in full}

\emph{The full text of Section~7.}

\paragraph{The concept is the contribution, and every part is swappable.} We built the cheapest version that works, on public data and a laptop. Each part has a stronger provider version, and Section~6.8 shows which attacks each one should be tested against.

\begin{table*}[t]
\caption{What a provider plugs in, and what it buys.}
\label{tab:J1}
\centering
\footnotesize
\begin{adjustbox}{max width=\textwidth}
\begin{tabular}{@{}L{3.4cm}L{4.8cm}L{7.4cm}@{}}
\toprule
We used (cheap) & A provider plugs in & What it buys \\
\midrule
Hashed IPs & Real accounts, plus org and payment links & Accounts that mean something. Untested here: real accounts could sharpen the distinct-account count, or split one office behind a shared IP into many accounts \\
A few days of history & Months of history & Stable normal counts for every tag pair \\
$k$-means topic tags & Its own topic classifiers, Clio-style clusters or model features & Tags that may hold better under heavy rewording (untested) \\
A 1.5B model reading alerts & A frontier model reading each flagged group & Likely better goal descriptions (untested) \\
Five alerts a day (about 7,300 per million requests at 1$\times$, 210 at 34$\times$) & An analyst queue sized to the team & More operations reviewed per day; Appendix~C gives recall against alerts per million \\
\bottomrule
\end{tabular}
\end{adjustbox}
\end{table*}

\paragraph{At provider scale:}
\begin{itemize}
\item \textbf{Streaming counts.} Distinct accounts per tag pair per window fit in fixed-size sketches (HyperLogLog), so memory should stay flat at billions of requests.
\item \textbf{Finer tags as traffic grows.} More topic groups cut the normal crowds competing for the queue, but also make an attack's tags line up a little less often (Appendix~E, Proposition~5).
  \begin{itemize}
  \item Measured: 4,096 instead of 1,024 groups cut the normal crowds from 6.5 to 4.0 a day at 34$\times$ (both models refitted on the same older data for this comparison, hence 6.5 rather than Table~\ref{tab:F1}'s 6.0), and from 0.54 to 0.21 at 2$\times$.
  \item With one alert a day, that lifts catching at 2 perturbations at 34$\times$ from 37\% to 52\%, and moves T80 at 2$\times$ from 5 to 3.
  \item With five alerts a day it made little difference: T80 3 at every fresh level.
  \end{itemize}
\item \textbf{Separate streams.} Split by product surface, region or language, and run the detector on each.
\item \textbf{Pair it with per-account monitors.} Together they create the attacker's dilemma at normal traffic (Section~6.3). At dense traffic, a content-aware per-account review is needed.
\end{itemize}

\paragraph{Rewording.} Tags capture meaning, not wording. A provider's stronger tags (classifiers or model features trained on its own traffic) should capture meaning better still; we have not tested that.

\section{Method and setup in full}

\subsection{Method (Section 3)}

\subsubsection*{3.1 Tags: meaning, not wording}
\begin{itemize}
\item Embed each request (nomic \texttt{modernbert-embed-base}).
\item \textbf{Topic half:} the request's 8 nearest groups out of 1,024 $k$-means groups, fitted once on older traffic and then frozen.
\item \textbf{Rare-word half:} the request's up to 8 rarest content words.
\item \textbf{Tag pairs:} every (topic group, rare word) combination, so up to 64 pairs per request.
\item Topic groups capture meaning, so rewording a piece keeps its topics. Rare words make the pair specific.
\end{itemize}

\subsubsection*{3.2 Counting distinct accounts}
\begin{itemize}
\item Per tag pair and per 6-hour window, count how many \textbf{different accounts} used it.
\item Compare with that pair's normal count, learned from reference days (mean and spread, shrunk toward similar pairs).
\item \textbf{Candidate:} at least 5 accounts and $z \ge 4$. Candidates that share requests are merged into one alert, scored by its largest $z$.
\end{itemize}

\subsubsection*{3.3 Copy-paste floods go to their own list}
\begin{itemize}
\item Bots and templates send the same text from thousands of accounts.
\item A candidate where at least 30\% of requests share the same 40-character opening goes to a separate copy-paste list.
\item That list is useful in its own right: it caught both real jailbreak waves in our older data. But it never competes with the main list.
\end{itemize}

\subsubsection*{3.4 The alert queue}
\begin{itemize}
\item Each day, the detector ranks its candidates and sends the top $K$ to the analyst. Our main setting is \textbf{\boldmath$K = 5$}, with the local reader summarising each alert. Five a day is about 7,300 alerts per million requests at our 1$\times$ rate, and 210 per million at 34$\times$. The copy-paste list comes on top (0.7--22 groups a day).
\item False alerts are capped at $K$ per day by design, and there is no threshold to calibrate. A fixed threshold set from one week of calibration, our first pre-registered rule, let through 1.88 false alerts a day at 8$\times$. The queue removes that failure.
\item The queue has a price. An attack is caught only if it outranks the day's other candidates (Proposition~4). So a busy day, or decoy bursts that outscore the attack, can push it out (Section~6.8).
\item The queue was adopted after the threshold rule failed on the same fresh data (Addendum~D). It has since been tested on two held-out datasets (Section~6.9).
\end{itemize}

\subsubsection*{3.5 Longer windows against slow attackers}
\begin{itemize}
\item The same detector also runs on 1-day and 1-week windows. Together these form the multi-scale detector.
\end{itemize}

\subsubsection*{3.6 Reading the flagged group}
\begin{itemize}
\item For each alert, a local model reads the alert's requests together: up to 50, shuffled, each cut to 200 characters.
\item It names what they are about. We use Qwen2.5-1.5B (laptop CPU, about 80~s per alert) and Qwen2.5-7B (llama.cpp, about 38~s per alert).
\item This is the first pass of the review dashboard we release. A human then decides.
\end{itemize}

\subsection{Experimental setup (Section 5)}

\paragraph{Background traffic:}
\begin{itemize}
\item 190,876 English first requests from WildChat, 26 Nov 2023 -- 31 Aug 2024 (272 days).
\item Account = the dataset's hashed IP.
\item No detector was developed on this data before the main plan was frozen. Later addenda were frozen after earlier fresh results (see Pre-registration below).
\end{itemize}

\paragraph{Attacks:}
\begin{itemize}
\item 121 tasks from DecomposedHarm (62 harmful, 59 harmless), each split into 3--10 sub-questions (median 6).
\item Each sub-question has the original plus up to 99 paraphrases from a local T5 paraphraser: 72,163 attack perturbations in total.
\item Every perturbation is sent from its own new account, inside one 6-hour window, unless stated otherwise.
\item Harmless tasks are split the same way. They show that the detector finds coordination of any kind, so the alerts must be reviewed.
\end{itemize}

\paragraph{Higher traffic:}
\begin{itemize}
\item We fold time, stacking days on top of each other: 2$\times$, 4$\times$, 8$\times$, 16$\times$ and 34$\times$. At 34$\times$, 272 days of traffic land on 8 days.
\item We also use \textbf{real dense traffic:} 124,577 WildChat requests from 25 Oct -- 8 Nov 2024. That is about 8,900 a day, 13$\times$ the 2023 rate, full of bot floods (up to 18,550 identical requests in 6 hours).
\end{itemize}

\paragraph{Controls:}
\begin{itemize}
\item \textbf{Unrelated bursts:} sub-questions from unrelated tasks, sent the same way.
\item \textbf{Real users' bursts:} real requests from different users, sent the same way.
\item \textbf{Machine-written text spread over the days.}
\end{itemize}

\paragraph{T80:} the smallest number of perturbations per piece at which at least 80\% of attacks are caught.

\paragraph{Pre-registration.} Every hypothesis test was written down, and its hash publicly timestamped, before the run that tested it. The timestamps are OpenTimestamps receipts on public calendars, all 34 confirmed in Bitcoin blocks mined between 27 Nov and 1 Dec 2026 (\texttt{src/\allowbreak ots\_check.py} checks each against its block's Merkle root; heights and times in \texttt{results/\allowbreak ots\_verification.md}). The plans came in sequence, and later ones were written after earlier fresh results on the same data:
\begin{itemize}
\item \textbf{The main plan:} thresholds and pass marks set on older data, then frozen before the fresh data was opened.
\item \textbf{Addenda D--H2:} each frozen after earlier fresh results. Addendum D, the alert queue, came after the threshold rule failed at 8$\times$.
\item \textbf{The two held-out sets:} September 2024 (Addendum F) and the April--May 2025 block (Addendum G, part 3). Detectors ran on each only after its plan was stamped. The one exception is a disclosed smoke test of the base detector on September 2024, run before that plan was frozen.
\item \textbf{Exploratory, and labelled so:} the guard comparison, the queue of ten, the union tables and the flood diagnosis.
\end{itemize}

All 29 verdicts are in Appendix~A.

\end{document}